\documentclass[twocolumn, fleqn]{doc_class}

\usepackage{lineno}

\usepackage[super, comma, sort&compress]{natbib}

\usepackage{multibib}
\newcites{m}{References}
\bibliographystylem{bib_style}
\newcites{met}{References (continued)}
\bibliographystylemet{bib_style}
\newcites{sup}{References (continued)}
\bibliographystylesup{bib_style}

\usepackage{newtxtext, newtxmath}
\usepackage[T1]{fontenc}
\usepackage[utf8]{inputenc}

\usepackage{ae, aecompl}
\usepackage{gensymb}
\usepackage{graphicx}
\usepackage[dvipsnames]{xcolor}
\usepackage{xspace}
\usepackage{soul}
\usepackage{booktabs}
\usepackage{adjustbox}
\usepackage{comment}
\usepackage{float}

\usepackage{amsmath}
\usepackage{commath}
\usepackage{siunitx}
\usepackage{nth}

\usepackage[capitalise, noabbrev]{cleveref}
\usepackage{enumitem}
\usepackage{csvsimple}
\usepackage{multirow}
\usepackage{array}
\newcolumntype{P}[1]{>{\centering\arraybackslash}p{#1}}

\crefname{figure}{Fig.}{Figs.}
\crefname{equation}{equation}{equations}

\usepackage[leftmargin=0pt,rightmargin=0pt,skipabove=2pt,skipbelow=2pt,innerleftmargin=5pt,innerrightmargin=5pt,innertopmargin=5pt,innerbottommargin=5pt,linewidth=0pt,innerlinewidth=0pt,middlelinewidth=0pt,outerlinewidth=0pt,roundcorner=0pt]{mdframed}

\newcommand{\orcidsymb}[2]{#1\href{http://orcid.org/#2}{\adjustbox{trim={-.15\width} {0\height} {-.15\width} {0\height},clip}{\includegraphics[height=10pt]{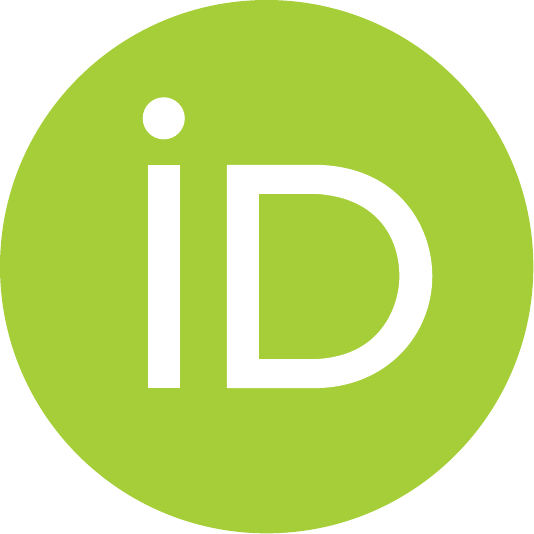}}}}

\newcommand{\angstrom}{\mbox{\normalfont\AA}}

\hypersetup{
    unicode=true,
    final=true,
    plainpages=false,
    pdfstartview=FitV,
    pdftoolbar=false,
    pdfmenubar=true,
    bookmarksopen=true,
    bookmarksnumbered=true,
    breaklinks=true,
    linktocpage,
    colorlinks=true,
    linkcolor=Blue,
    urlcolor=Blue,
    citecolor=Blue,
    anchorcolor=green
}
\AtBeginDocument{
    \hypersetup{
        pdftitle={A Truncated Accretion Disk Around A Black Hole},
        pdfauthor={Sobrino Figaredo et al.},
        pdfsubject={},
        pdfkeywords={{accretion disks, black hole physics} -- {quasars: supermassive black holes, individual (Mrk\,279)} -- {galaxies: Seyfert} -- {techniques: spectroscopic}}
    }
}

\usepackage{paralist}
\makeatletter
    \def\@biblabel#1{\@ifnotempty{#1}{#1}}
    \def\NAT@anchor#1#2{
        \hfilneg\hyper@natanchorstart{#1\@extra@b@citeb}
        #2.
        \hyper@natanchorend
    }
\makeatother

\renewenvironment{thebibliography}[1]{%
    \newpage
    \section*{\normalsize \refname}
    \setlength{\parindent}{0pt}
    \inparaenum
}{\endinparaenum}

\DeclareRobustCommand{\VAN}[3]{#2}
\let\VANthebibliography\thebibliography
\def\thebibliography{\DeclareRobustCommand{\VAN}[3]{##3}\VANthebibliography}

\title{A Truncated Disk is Revealed by Light Echoes from an Active Supermassive Black Hole}

\author[]{{\orcidsymb{ Catalina Sobrino Figaredo}{0000-0001-9704-690X}$^{\hyperlink{inst:Haifa}{1},
\hyperlink{inst:HCPTA}{2}}$\thanks{E-mail: \href{mailto:csobrinofigaredo@gmail.com}{csobrinofigaredo@gmail.com}}, \orcidsymb{Doron Chelouche}{0000-0002-4830-7787}$^{\hyperlink{inst:Haifa}{1}, \hyperlink{inst:HCTPA}{2}}$\thanks{E-mail: \href{mailto:doron@sci.haifa.ac.il}{doron@sci.haifa.ac.il}}, \orcidsymb{David V. Bowen}{0000-0003-2388-8172}$^{\hyperlink{inst:Princeton}{3}}$, \orcidsymb{Shai Kaspi}{0000-0002-9925-534X}$^{\hyperlink{inst:TAU}{4}}$,}
    \newauthor{
    \orcidsymb{Martin W. Ochmann}{0009-0008-3300-0089}$^{\hyperlink{inst:Gottingen}{5}}$,
    \orcidsymb{Carina Fian}{0000-0002-2306-9372}$^{\hyperlink{inst:INAF}{6}}$, 
\orcidsymb{Sreehari Harikesh}{0000-0001-9661-9702}$^{\hyperlink{inst:Haifa}{1}, \hyperlink{inst:HCTPA}{2}}$,
    \orcidsymb{Victor Oknyanksy}{0000-0002-3174-4307}$^{\hyperlink{inst:Haifa}{1},
\hyperlink{inst:HCTPA}{2}}$,
}
\newauthor{
    \orcidsymb{Wolfram Kollatschny}{0000-0002-0417-1494}$^{\hyperlink{inst:Gottingen}{5}}$,
    \orcidsymb{Martin Haas}{0000-0002-7284-0477}$^{\hyperlink{inst:Bochum}{7}}$, \orcidsymb{Shahar Hadar}{0000-0002-6960-0704}$^{\hyperlink{inst:Haifa}{1},\hyperlink{inst:HCTPA}{2},\hyperlink{inst:Oranim}{8}}$
}
}

\pubyear{2025}

\begin{document}
\maketitle

\begin{abstract}
    \begin{mdframed}[backgroundcolor=black!5]
Accretion phenomena shape structures across the universe, from stars and planets to the cosmic web. It is widely accepted that supermassive black holes grow during the active phases of their host galaxies by accreting material through a rotationally supported accretion disk\citem{Shakura1973}, giving rise to the quasar phenomenon\citem{Alexander2025}. However, the details of the process remain contentious as the disk cannot be spatially resolved by direct imaging and the contribution of non-disk components to the observed signal may be non-negligible \citem{Cackett2018,Chelouche2019,Fian2023}. Here we report observations by the \textit{Hubble Space Telescope} of the low-luminosity quasar Mrk\,279 that enable the extraction of its bare accretion-disk spectrum through reverberation mapping\citem{Cackett2021}. The spectrum reveals a remarkably featureless continuum signal that is well fit by standard models but has an unexpectedly small effective outer radius compared to theoretical predictions\citem{Goodman2003}, possibly due to shielding effects. Importantly, a significant and potentially dominant fraction of the nuclear ultraviolet-to-near-infrared signal is associated with non-disk emission, whose spectrum exhibits a rich set of broad-line and continuum features. This has far-reaching implications for models of accretion, quasar physics, and the reliable estimation of the properties of supermassive black holes over cosmic time.    
    \end{mdframed}
\end{abstract}
\nokeywords


Supermassive black holes (SMBHs) are known to reside in the centers of  galaxies\citem{Gebhardt2000}, and yet the routes by which they form remain uncertain. They likely originate as low-mass seeds in the early universe and grow through accretion and mergers as part of hierarchical cosmic-structure formation\citem{Alexander2025}. Efficient accretion episodes ignite the quasar phenomena, during which infalling material forms a rotationally supported accretion disk\citem{Shakura1973} (AD) around the SMBH. The resulting ultravoilet (UV) to optical emission from the AD can outshine the host galaxy, making its spectrum a powerful probe of accretion and SMBH physics out to cosmological scales\citem{Davis2007}.

The AD spectrum arises from the combined emission of multiple annuli\citem{Shakura1973} spanning three regions: (1) the hot inner disk, which produces far- and extreme-UV (FUV/EUV) radiation, is sensitive to the physics near the innermost-stable co-rotation-orbit (ISCO) and, possibly, to heat advection\citem{Szuszkiewicz1996}; (2) the self-similar disk, often expected to yield UV–to-near-infrared (IR) emission with a spectral density, $F_\nu\propto\nu^{\alpha}$ (where $\alpha = 1/3$ for local blackbody emission\citem{Shakura1973}); and (3) the cooler outer, self-gravitating disk at $\gtrsim 10^3$ Schwarzschild radii ($R_s$), where alternative steady-state configurations, including star formation, can produce an IR spectral break \citem{Goodman2003,Sirko2003}. Additional scales may arise due to AD winds\citem{Czerny2011,Laor2014}, the onset of thermal instability\citem{Hogg2018}, or disk gaps \citem{Gultekin2012} among other options. Modeling their spectral signatures and confronting those with observations is key to understanding quasar physics and feedback \citem{Davis2011,Czerny2011,Laor2014}, quantifying the SMBH census with implications for mass and spin evolution\citem{Berti2008}, and predicting low-frequency gravitational-wave emission\citem{Gultekin2012}.

Despite significant advances in modeling the emission of ADs, substantial tension persists between theory and observations \citem{Koratkar1999}. In particular, quasars generally exhibit UV–optical continua that are redder ($\alpha \simeq -0.5$)\citem{VandenBerk2001} than predicted by models\citem{Davis2007}, with recent variability studies implying somewhat bluer spectra, whose interpretation leads to contradictory conclusions\citem{Kokubo2014,Weaver2022}. The discrepancy can be attributed to contamination by non-disk and host-galaxy emission\citem{Korista2001,Cackett2018,Chelouche2019,Netzer2022,Fian2023}, intrinsic reddening\citem{Davis2007,Weaver2022}, varying mass accretion rate through the AD\citem{Laor2014}, non-standard AD temperature profiles\citem{Son2025}, or radiative transfer effects in the disk atmosphere\citem{Laor1989,Hall2018}. Importantly, it remains unclear whether the tension reflects shortcomings in AD modeling\citem{Koratkar1999} or challenges in isolating the intrinsic disk spectrum. Interestingly, some objects, when observed in polarized IR light, do exhibit a rough $\alpha=1/3$ scaling, as predicted by naive AD models, but fail to reveal the energetic regions of the disk\citem{Kishimoto2008}. In conclusion, the underlying spectrum of ADs during the active phase of SMBH is subject to much debate.

This work addresses the above knowledge gap by distilling the bare UV-to-NIR AD spectrum in a typical low-luminosity quasar (Mrk\,279), for which unique data allow the spectral decomposition of the nuclear signals at the light-curve level. This approach enables us to identify distinct structures in the SMBH vicinity, whose angular scales over the sky are of the order of $10^{-6}$\,asec, encompassing a wide spectral range, and thereby surpassing the capabilities of alternative observational means. We describe the observations, then extract the AD spectrum via reverberation mapping (RM)\citem{Cackett2021}, supported by qualitative modeling of the nuclear signals. We conclude with a discussion of the physical and observational implications, with technical details deferred to the Methods section.

\begin{figure*}
\includegraphics[width=0.98\linewidth]{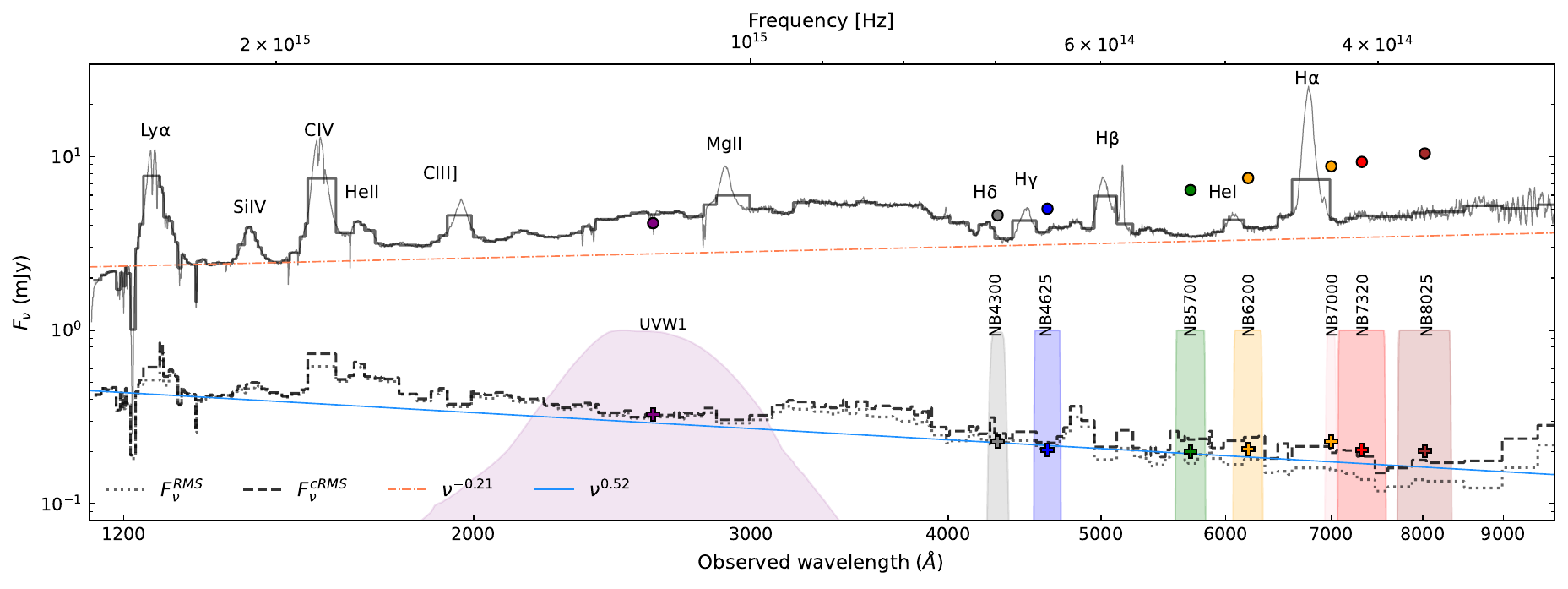}
\caption{\textbf{Mean \& RMS HST spectrum of Mrk\,279.} The grey line shows the mean spectrum, obtained by combining all individual HST exposures. The black solid histogram represents the optimally binned mean spectrum. The identically binned RMS spectrum before interference corrections are applied ($F_\nu^\mathrm{RMS}$) is plotted as a solid pointed black histogram, with the (interference-corrected) RMS spectrum ($F_\nu^\mathrm{cRMS}$) plotted as a  dashed histogram. The photometric filter ranges are overplotted as colored regions, with filter names labeled. The mean photometric flux levels are shown as circles and the RMS as crosses, where the last has been scaled down by a factor of 3.5 to match the HST level. Orange dash-point line and blue solid line show the power-law fits to the mean and RMS spectra, respectively, with exponents $\alpha_{\rm{mean}}\sim-0.2$ and $\alpha_{\rm{RMS}}\sim0.5$.
All fluxes have been corrected for Galactic extinction.}
\label{fig:spec}
\end{figure*}

\subsection*{Preliminaries}

The methodology adopted in this study is motivated by the premise that the identification and characterization of physically distinct, spatially unresolved components of quasars can be achieved by exploiting the intrinsic variability of these sources \cite{Cackett2021}. In particular, temporal radiative fluctuations originating in the immediate vicinity of the SMBH -- for example, within the inner AD -- induce time-delayed emission responses (echoes) from the surrounding reprocessing regions, which can be used to constrain their physical properties. A salient example is the characterization of the broad-line region (BLR) in quasars using RM, which is at the core of SMBH mass estimation techniques, and whose results have recently been validated by interferometric measurements of nearby quasars\citem{Zhang2019}. Moreover, RM enables the spectral decomposition of spatially unresolved signals that are correlated in wavelength and time, provided that the contributing components exhibit sufficiently distinct variability patterns and that the varying source is adequately monitored over a broad wavelength range\citem{Chelouche2019}. Specifically, it has recently revealed a dual origin (AD and BLR) for the UV–optical continuum emission in quasars\citem{Cackett2018,Chelouche2019,Netzer2022}, which is consistent with microlensing data\citem{Fian2023}. 

Motivated by these developments, we carried out a high-cadence, UV–IR spectro-photometric monitoring campaign of Mrk\,279, a well-studied, low-redshift ($z\simeq 0.03$), unobscured, low-luminosity quasar hosting a SMBH with a reported mass of $\sim 3\times10^7\,\mathrm{M_\odot}$ (where $\mathrm{M_\odot}$ denotes the solar mass)\citem{Chelouche2019}. The \textit{Hubble Space Telescope} (\textit{HST}) monitored the source over a period of 40 days with approximately daily UV–to-near IR (NIR) coverage, utilizing the low-resolution gratings of the Space Telescope Imaging Spectrograph (STIS). Concurrently, the Neil Gehrels \textit{Swift} Observatory conducted coordinated monitoring over a longer temporal baseline with a typical cadence of $\simeq 3$\,days, and the Wise Observatory (WO) obtained narrow-band (NB) photometric observations for $\sim 2$\,years with comparable sampling. A comprehensive description of data acquisition, reduction procedures, and analysis methodologies is provided in the Methods.

Combining the \textit{HST} spectra, we find that the mean spectrum of Mrk\,279 (Fig. \ref{fig:spec}), which is not affected by host-galaxy contamination (see extended data Fig. \ref{fig:2D}), exhibits a spectral slope of $\alpha\simeq -0.2$ ($\alpha \simeq -0.4$ in the optical) that is typical of sources with higher luminosity\citem{VandenBerk2001,Davis2007}. The square root of the excess variance spectrum, henceforth termed the RMS spectrum, $F_\nu^\mathrm{cRMS}(\lambda)$, which is a measure of the net variability of the source after subtracting the contribution of the measurement noise to the variance and correcting for light-curve interference effects (see Methods), is much bluer, with $\alpha \simeq 0.5$, consistent with our longer photometric campaign (Fig. \ref{fig:spec}), and typical of other objects\citem{Weaver2022}. 

In the time domain, Mrk\,279 remains remarkably stable. By combining the \textit{HST} spectra to construct optimally binned, multiband light curves spanning the UV–NIR wavelength range (see Methods and Extended Data Fig. \ref{fig:HST_LCs}), we measured the interband time delays relative to the light curve at $\lambda_0 = 1165 \pm 5\,\angstrom$. This reference band was selected for its shortest auto-correlation timescale and regular variability pattern, as quantified by the von Neumann statistic (see Methods). The resulting time-delay spectrum, $\tau(\lambda)$, increases sharply toward longer wavelengths and reveals features associated with the BLR, including signatures of broad emission lines and the Balmer radiative recombination continuum (RRC)\citem{Cackett2018} (see Extended Data Fig. \ref{fig:pearson}). Applying the same analysis to two distinct epochs of our photometric monitoring campaign (extended data Fig. \ref{fig:NB_LCs}), we obtain, on average, a similar trend in $\tau(\lambda)$, which also agrees with results from previous optical RM campaigns conducted in 2017.\citem{Chelouche2019} Therefore, Mrk \,279 appears to be in a stable reverberation state, thus implying the contribution of compact and extended emission regions to the continuum signal\citem{Chelouche2019}.

\begin{figure*}
\includegraphics[width=0.98\linewidth]{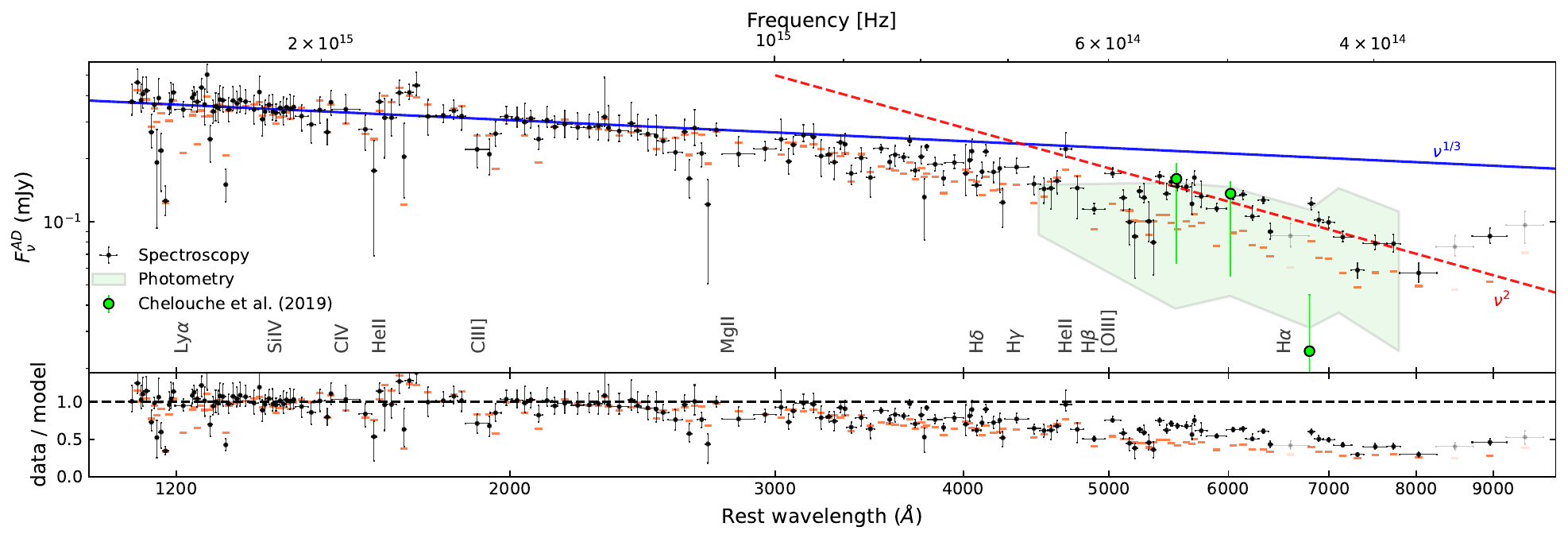}
\caption{\textbf{Deduced AD emission template for Mrk\,279.} Continuum spectrum extracted by the bivariate analysis, with centroid measurements shown as black points. Orange horizontal bars indicate the independent results from {\sc Javelin}. Semi-transparent symbols denote wavelengths with lower quality lightcurves. The blue curve illustrates the $\nu^{1/3}$ spectral dependence expected for a standard thin accretion disk, while the dashed red curve marks the Rayleigh–Jeans limit ($\nu^{2}$). The green shaded region represents the continuum level inferred from photometric data (\textit{Swift}/UVW1 and NB filters), and the green circles show previously published narrow-band measurements, rescaled by a factor of three for comparison. The bottom panel displays the ratio of the observed data to the model, with the model given by the standard thin disk $F_{\nu}\propto\nu^{1/3}$ spectrum.}
\label{fig:AD}
\end{figure*}

\subsection*{Spectral extraction of the AD signal}

Isolating the bare compact-AD signal with RM also requires quantifying the BLR's diffuse emission contribution. We self-consistently delineate both emission components based on light-curve modeling.

\noindent \textbf{RM analysis.} 
 
The light curve at wavelength $\lambda>\lambda_0$ is modelled as a weighted superposition of an undelayed component, $F_\nu(\lambda_0,t)$, and a delayed component, $F_\nu(\lambda_0,t-\tau)$, such that
\begin{equation}
F_\nu^\mathrm{model} (\lambda,t)= \underbrace{(1-\gamma(\lambda))F_\nu(\lambda_0,t)}_\text{compact component}+\underbrace{\gamma(\lambda) F_\nu(\lambda_0,t-\tau(\lambda))}_\text{extended component}.
\label{bizone2}
\end{equation}
(This is identical to the more general Eq.~\ref{bizone3} in Methods by setting $\tau_c=0$.) Thus, this version of the model assumes that the AD continuum is varying coherently across the UV-IR band, which is consistent with the theoretical predictions for the UV-to-NIR lag from an irradiated AD in Mrk\,279 of $\sim 0.5$\,days\citem{Chelouche2019} (see extended data Fig. \ref{fig:pearson}) and given the cadence of our \textit{HST} campaign (see further justification for this model below). 

Maximizing the Pearson correlation coefficient between the model and the data (Eq.~\ref{pearson} with $\tau_c=0$), we obtain a solution for the delayed continuum component characterized by a time delay of $\tau \sim 1.5$\,days across the ultraviolet band. This delay is consistent with the lags measured for the prominent high-ionization emission lines, as well as for the Balmer radiative recombination continuum (RRC) at $3000\angstrom \lesssim \lambda \lesssim 4000\angstrom$, hinting a common origin in diffuse BLR emission. At longer, optical-to-infrared wavelengths, the inferred delays increase and exhibit a bifurcation, indicative of an additional, more extended continuum-emitting region that is likely associated with the low-ionization BLR (see Extended Data Fig.~\ref{fig:biv_delays}). 
\begin{figure*}
\includegraphics[width=0.98\linewidth]{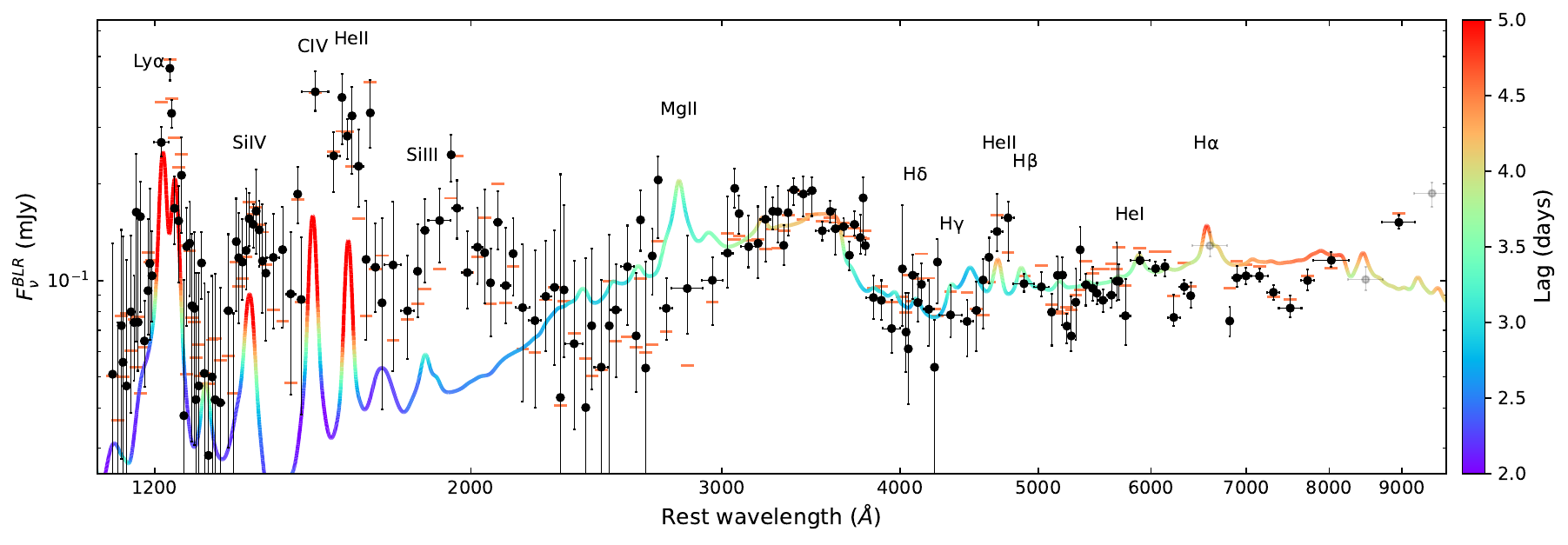}
\caption{\textbf{Deduced BLR emission template for Mrk\,279.} The BLR spectrum is shown as black points (bivariate analysis) and as orange horizontal bars ({\sc Javelin}). Overplotted in colored ribbon is the synthetic spectrum of a three-zone radiation-pressure confined BLR model, which qualitatively traces the data, especially at optical wavelength (see text). Colors mark the  centroid time-delays as predicted by the model (see color bar), which are qualitatively consistent with the continuum lag measurements exhibiting short continuum lags at short wavelengths that increase with wavelength, and peak at $\sim 8000\angstrom$ (see extended data Fig. \ref{fig:biv_delays}). Predicted lags combine line and continuum emission from the BLR, and hence direct comparison with emission-line delays is unwarranted (e.g. for the MgII line).}
\label{fig:BLR}
\end{figure*}

Crucially for extracting the AD spectrum, the bi-zone analysis constrains the fraction of the delayed continuum component to the variable flux, $\gamma$ (see Eq. \ref{gamma}), which grows with wavelength, with $0.1 \lesssim \gamma(\tau)\lesssim 0.8$, and peaks at emission-line and Balmer-RRC wavelengths, as expected (see extended Data Fig. \ref{fig:biv_delays}). It does not exhibit bifurcation at long wavelengths, and the values agree with an independent forward-modeling analysis using Gaussian-process Bayesian-scheme light-curve modeling (see Methods). Similar trends appear in the NB and \textit{Swift} data, though with larger uncertainties due to the poorer cadence. We also confirm that any intrinsic AD delays due to disk irradiation of order a day -- simulated by setting $\tau_c$ to finite values -- do not appreciably alter the inferred $\gamma (\lambda)$ values (see Methods).

\noindent \textbf{Spectral decomposition.} Because RM is sensitive only to the variable flux components, $\gamma$ measures the fraction of the varying signal arising from delayed diffuse emission. This enables construction of two RMS spectra: 1) the diffuse BLR spectrum $F_\nu^\mathrm{BLR}(\lambda)\equiv \gamma(\lambda)F_\nu^\mathrm{cRMS}(\lambda)$; and 2) the compact spectral component, $F_\nu^\mathrm{AD}(\lambda)\equiv [1-\gamma(\lambda)]F_\nu^\mathrm{cRMS}(\lambda)$. As shown in Fig.~\ref{fig:AD}, the latter spectrum is largely free of broad lines, blends, and the Balmer RRC that dominate the full RMS spectrum, though depressions remain at strong-line wavelengths due to modeling assumptions (single-component delays capped at 15 days, i.e. $\sim 30$\% of the duration of the time-series). We therefore associate this emission component with a compact AD. In contrast, the BLR spectrum (Fig. \ref{fig:BLR}) contains the expected high-ionization lines, the Balmer RRC, and a diffuse continuum across the UV–NIR, while slowly responding low-ionization lines, such as the Balmer series and the Mg\,II line, contribute little over the campaign timescale. The relatively clean separation to BLR-free and BLR-rich spectral templates is not as clean if longer AD time-delays ($\tau_c>2$\,days) are assumed or if the mean rather than the RMS spectrum is used to calculate $F_\nu^\mathrm{BLR}(\lambda),~F_\nu^\mathrm{AD}(\lambda)$.

A fit to the short-wavelength segment ($<3000\angstrom$) of the AD spectrum, spanning 0.5\,dex in photon energy, yields $F_\nu^\mathrm{AD}\propto \nu^{0.4\pm0.1}$, in agreement with the predictions of standard black-body emitting self-similar thin-disk models\citem{Shakura1973}, without requiring additional reddening. However, at longer wavelengths, the spectrum exhibits a downward curvature toward a dependence $F_\nu^\mathrm{AD}\propto \nu^{2}$, reminiscent of a Rayleigh–Jeans tail (Fig.~\ref{fig:AD}). A similar trend is present in the NB and \textit{Swift} W1-band data (albeit with larger uncertainties in $\gamma$; see Extended Data Fig.~\ref{fig:biv_delays}), and is consistent with earlier indications of such behavior in optical-only analyses that were nevertheless subject to substantially larger measurement uncertainties\citem{Chelouche2019}. Extensive tests for observational and methodological systematics (see Methods) do not eliminate this spectral curvature, and we are unable to identify any reasonable correction that would recover a single $\nu^{1/3}$ power-law description over the full frequency range.

\begin{figure}
    \centering
\includegraphics[width=0.98\linewidth]{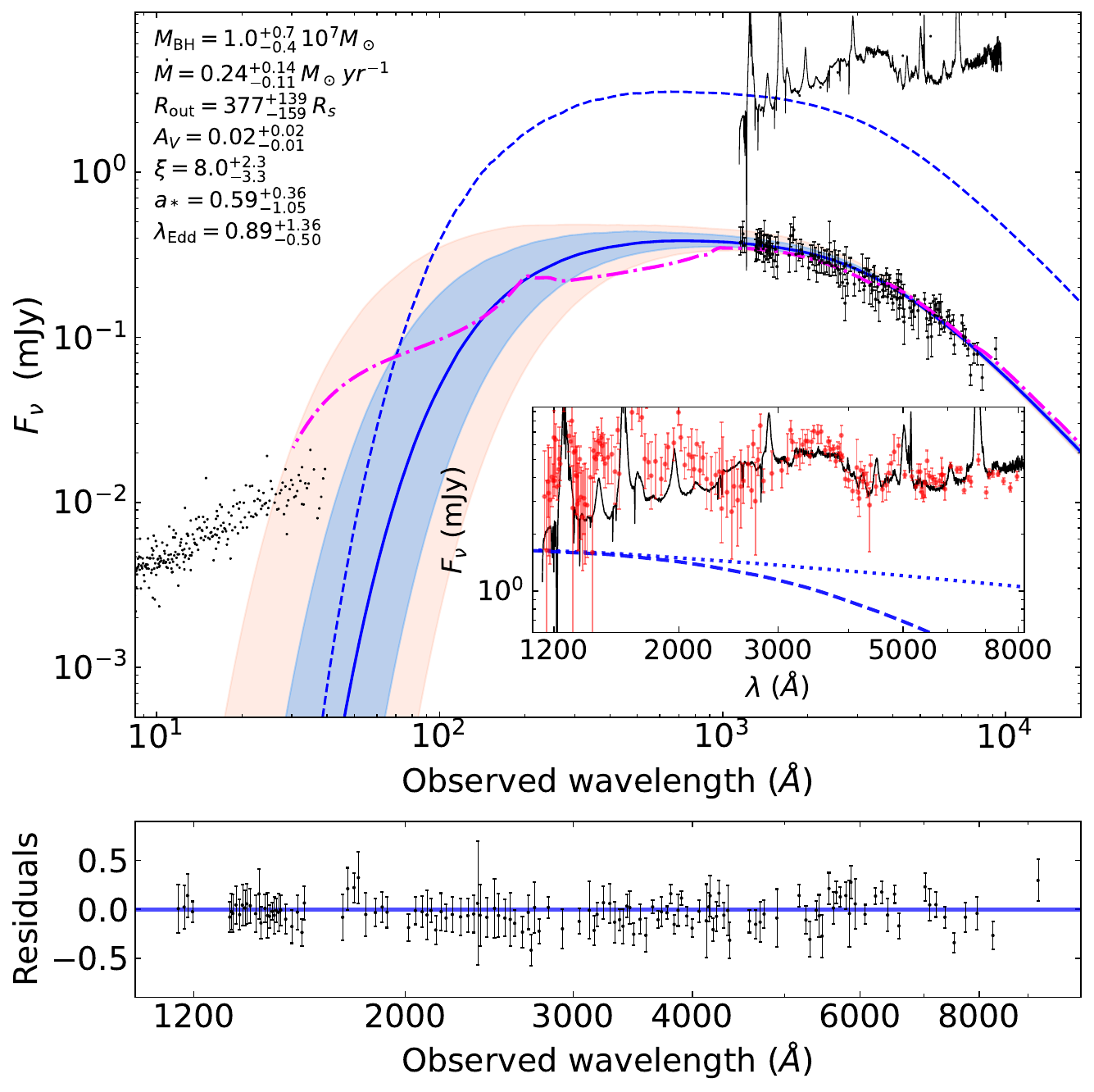}
    \caption{\textbf{AD models for the compact continuum emission component in Mrk\,279.} The solid-blue (dashed-blue curve) curve represents the maximum-a-posteriori model (before applying $\xi$ correction; see Methods) for the standard disk. Shaded (dark-blue/light-pink) regions denote (68\%/95\%) posterior-uncertainty interval based on $10^3$ random draws. The legend lists the posterior median model characteristics. The magenta dashed-pointed curve shows the {\sc agnspec} model for the standard-disk parameterization. The mean \textit{HST} spectrum is plotted as a black line. The best-fit standard ({\sc agnspec}) AD model has $\chi_\nu^2=1.17\pm 0.12$ ($\chi_\nu^2 \simeq 1.10$) for $\sim130$ d.o.f. The lower panel shows the data-to-model ratio. The inset shows a qualitative agreement between the mean spectrum and a model for a spatially extended version ($R_\mathrm{out} \to \infty$; dotted blue line) of the truncated best-fit standard AD model (dashed line) to which the BLR emission template was added (red points).}
    \label{fig:subset_mbb}
\end{figure}

\subsection*{Physical modeling of the spectral components}

We do not attempt to provide a full physical description of the nuclear spectra, but rather use simplified modeling as a corroborative means for our spectral decomposition scheme, and gain qualitative understanding of the findings.

\noindent \textbf{BLR modeling.} We compare photoionization-model predictions to $F_\nu^\mathrm{BLR}(\lambda)$. The BLR is strongly stratified, containing multiple thermal and kinematic components\citem{Fian2023}. Rather than modeling it in full, we adopt a differentially weighted, three-component model whereby clouds are located at 1.5, 3.5, and 10 light-days from the SMBH, which correspond to the inferred light crossing distances for the diffuse component by our RM scheme (see extended data Fig. \ref{fig:biv_delays}). The clouds are photo-ionized by our best-fit AD model (see below) and are radiation-pressure confined\citem{Baskin2014}. The gas metalicity is assumed to be four times the solar value with its composition taken from starburst models, as appropriate for quasar BLRs, and with the gas kinematics following that of an inclined Keplerian disk set by the SMBH mass (see Methods).

Figure ~\ref{fig:BLR} shows the optimal synthetic spectrum calculated by the model. Also shown are centroid time-delay predictions of the model. Overall, the major features of the template are reasonably well traced: the spectral shape at long wavelengths matches the observations with time-delay predictions rising steeply toward long optical wavelengths (c.f. extended data Fig. \ref{fig:biv_delays}). Balmer-line emission is suppressed by collisional de-excitations in high-density compressed gas. At short FUV wavelengths the time-delays are shorter in spectral regions free of line emission, as observed. Nevertheless, discrepancies remain at $\sim 2000\angstrom$. We suspect this is partly due to our standard AD model under-predicting the EUV flux, resulting in reduced high-ionization line emission. Additionally, our $\gamma$ values may be over-estimated in this wavelength range, resulting in an over-estimated BLR signal and an under-estimated AD signal (see Fig. \ref{fig:AD} and extended data Fig. \ref{fig:biv_delays}). In conclusion, the overall consistency between the model and the BLR template across the full spectral range provides substantive support for the signal decomposition scheme adopted in this work.

\begin{figure*}
\includegraphics[width=0.98\linewidth]{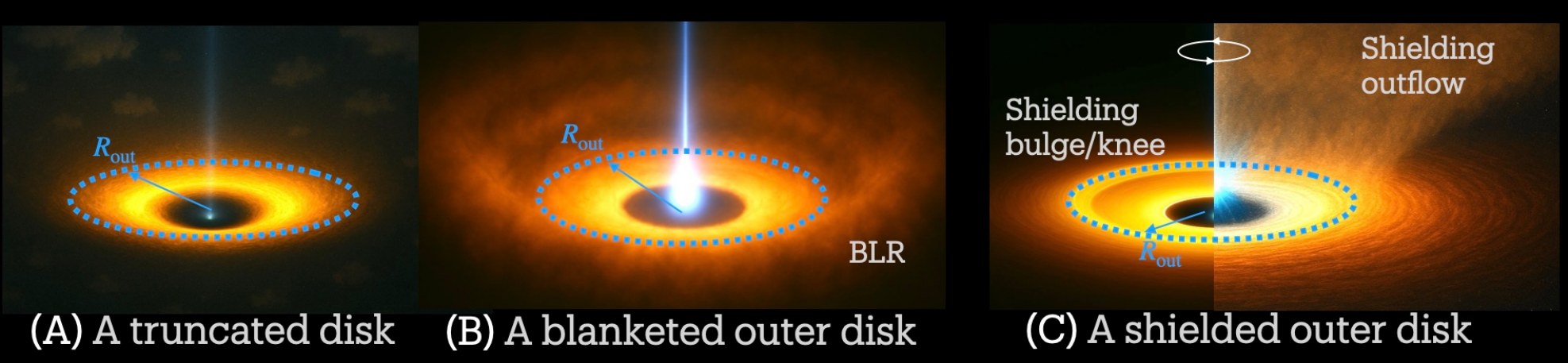}
\caption{\textbf{Qualitative depiction of three possibilities for a truncated AD in AGN.} \textit{Left:} (A) A physically truncated disk, which suppresses all emission beyond $R_\mathrm{out}$. In this scenario, BLR clouds may be physically disconnected from the AD. \textit{Middle:} (B) The outer disk is blanketed by the BLR, which is depicted here as a thick inner bowl-shape torus, and its luminosity is converted to its kinetic and thermal energy via reprocessing. \textit{Right:} (C) The outer emitting disk is shielded from the irradiating perturbing signal due to a) an optically thick outflow at its base (depicted as an expanding conical wind), or b) a bulge (failed wind?) with a scale height larger than the AD, or a knee that casts a shadow over the outer disk. In either case, azimuthal symmetry is assumed, and the outer disk may not be visible in the RMS spectrum but will contribute to the mean signal. In all drawings a compact irradiating source is depicted just above the SMBH, perhaps associated with a compact corona or with the base of a jet (blue source).}
\label{fig:options}
\end{figure*}

\noindent \textbf{AD modeling.} Given the smoothly varying form of $F_\nu^\mathrm{AD}(\lambda)$, which is indicative of a transition from self-similar AD emission with spectral index $\alpha = 1/3$ to a Rayleigh–Jeans tail, we model the source as a geometrically thin, optically thick AD truncated at an outer radius $R_\mathrm{out}$. We impose a zero-torque boundary condition at the ISCO and investigate two emission prescriptions: a pure-BB model and a modified-BB model that approximates disk-atmosphere effects (see Methods). Each model is parameterized by  $M_\mathrm{BH}$, $a_\ast$, $\dot{M}$, and the disk outer radius, $R_\mathrm{out}$. Visual dust extinction, $A_V$ (assuming a Galactic reddening law), and a normalization factor $\xi$ that relates the total flux to the RMS flux are included as additional parameters. Adopting conservative priors (see Methods), we obtain a best-fitting pure-BB AD model (and an equivalently good modified-BB AD model) that successfully reproduces the observed RMS spectrum (Fig. \ref{fig:subset_mbb} and Extended Data Fig. \ref{fig:subset_mbb2}).

The best-fit model yields an AD luminosity about 30\% higher than the mean level at $\lambda_0$, after removing the BLR contribution, and with a bolometric luminosity of $\simeq 10^{45.1\pm0.4}\,\mathrm{erg~s^{-1}}$, which is consistent with previously reported calorimetric estimates of dust emission\citem{Raimundo2012}. The mean flux level is therefore consistent with a disk inclined by $\sim 40\degree$, which is similar to the reported BLR inclination of $\sim 30\degree$ for this source\citem{Williams2018}. With an Eddington rate, $\lambda_\mathrm{Edd} >0.2$ the innermost disk may be prone to advection. Reddening toward the AD is minimal, with the spin being loosely constrained but disfavoring retrograde accretion. Modified-BB models give qualitatively similar results. We further note that similar quality fits are obtained when using more detailed radiative-transfer calculations (via the \textsc{agnspec} package\citem{Hubeny2000}), and that the models agree with contemporaneous \textit{Swift} soft X-ray data (see Fig. \ref{fig:subset_mbb}).

Importantly, all model variants explored here require that the variable part of the disk be truncated at $R_\mathrm{out}\simeq 0.4\pm0.1$\,light~days, i.e., at $\sim 400R_s$ for $M_\mathrm{BH}\simeq 10^7\mathrm{M_\odot}$ ($R_s=2GM_\mathrm{BH}/c^2$ is the Schwarzschild radius) and below the scale where gravitational instability should set in at $\gtrsim 2000R_s\simeq 2$\,light-days\citem{Goodman2003}. The finite cutoff is robust to bias corrections in the RMS spectrum and in $\gamma$ determination (see Methods). To the best of our knowledge, this is the first time an outer AD transition scale is reported for an accreting black hole.

\subsection*{Discussion}

\noindent \textbf{Inner disk physics.} 
We demonstrate, for the first time, that the inner AD is consistent with exhibiting a self-similar structure out to $R_\mathrm{out}$, characterized by a spectral power-law index of $\alpha \simeq 1/3$. This behavior is consistent with an AD temperature profile of the form $T(r)\propto r^{-3/4}$, where $r$ denotes the radial coordinate within the disk. This agrees with standard model predictions for the self-similar regime of viscously heated, radiatively cooled geometrically thin BB emitting disks\citem{Shakura1973}. In particular, we do not find supportive evidence for much shallower\citem{Cornachione2020} or steeper\citem{Blackburne2011} temperature profiles that are often deduced by microlensing studies, which may be affected by diffuse BLR emission\citem{Fian2023}. 

There is no \emph{a priori} requirement that the observed dependence of $\alpha \simeq 1/3$ characterizes the variable component of AD. That this is indeed the case strongly suggests that the physical mechanism driving the variability both (i) scales with the viscous heating term (i.e., \ $\propto r^{-3}$) and (ii) transmits perturbations across the UV–optical emitting AD on timescales of $< 1$\,day, which for the case of Mrk \,279, are consistent with propagation speeds of order the speed of light. These characteristics are fully consistent with the inner AD being illuminated by an elevated variable source of radiation (the “lamp-post” model\citem{Emmanoulopoulos2014}). We note that this does not exclude additional sources of variability that may operate on different timescales than those probed here.

Although the observations are consistent with pure BB emission, theory predicts modest radiative-transfer effects in the observed wavelength range\citem{Hubeny2000}. These are expected to produce slightly steeper spectral slopes at wavelengths shortward of prominent absorption edges, such as the Balmer edge (see Fig. \ref{fig:subset_mbb}). Currently, these  deviations cannot be established with high statistical significance, as the corresponding improvement in the quality of the (global) fit is marginal ($\delta\chi_\nu^2\simeq -0.07\pm0.17$). Future RM campaigns may be able to place tighter constraints on deviations from a pure powerlaw dependence thereby shedding light on radiative-transfer processes in the AD atmosphere, with important implications for the viscosity term (the $\alpha$ parameter\citem{Shakura1973}), the role of non-thermal pressure in determining the disk scale height and the formation of the disk corona, as well as for understanding the physical mechanisms underlying quasar variability\citem{Dexter2019}.

We do not find significant deviations from a UV powerlaw over $\sim 0.5$\,dex in photon energy, which can be used to constrain deviations from self-similar behavior. Specifically, it can be used to set limits on spatial $\dot{M}$ variations (perhaps due to fluctuations in the viscosity heating term\citem{Lyubarskii1997} or due to gaps formed by black-hole binary interaction\citem{Gultekin2012}) over inner-AD scales. It can also be used to set upper limits on the role of energy extraction from a spinning SMBH, which are expected to lead to a steeper spectral slope\citem{Weaver2022}. Further, if disk variability is due to irradiation by a central source then the spectral slope may be used to constrain the inner-disk profile, whether flat (consistent with an $\alpha=1/3$ dependence), convex, or concave. This may shed light on relevant physical scales such as the AD-BLR interface, and  the possibility of disk self-shielding (see below).

We find no indication for significant extinction toward the AD (via related reddening), which has been suggested as a possible explanation for the longer than predicted continuum time-delays in quasars\citem{Gaskell2017}. Although large dust grains, which would lead to substantial extinction with little reddening, cannot be excluded\citem{Gaskell2017}, this scenario would require higher $\dot{M}$ than found here, and may lead to slim-disk configurations with spectral flattening at short wavelengths\citem{Szuszkiewicz1996}, which is not observed. Similarly, we do not find evidence for strong advective losses due to inner-disk (down to a few tens of $R_s$) outflows, which would alter the FUV slope\citem{Laor2014}, thereby hinting that the recently reported ultra-fast outflows in Mrk\,279 are either intermittent, having mass-loss rates much below the threshold for effective feedback\citem{Miller2025}, or originate beyond the inner disk.

\noindent \textbf{Outer disk physics.} The implied truncation at $\sim 400R_s$ is an order of magnitude smaller than the predicted scale for gravitational instability in ADs, $R_\mathrm{sg}$.\citem{Goodman2003} Interestingly, it qualitatively matches the outer radius scales implied for some tidal disruption events\citem{Guolo2025}, which, unlike Mrk\,279, are short lived with AD masses of the order of a stellar mass. In our case, the compact-disk mass is $\sim 10^4\,\mathrm{M_\odot}$\citem{Goodman2003}, which implies a quasar lifetime $< 10^5$\,year at the current accretion rate -- i.e., shorter than the canonical quasar lifetime of $\sim 10^7$\,years\citem{Yu2002}. If true then this means that despite its properties, which are typical of quasars, Mrk\,279 is observed during an extremely short phase of its evolution, or that quasar lifetimes are much shorter than the Salpeter time\citem{Durovcikova2025}. If indeed $R_\mathrm{sg}\sim R_\mathrm{out}$ then this implies that the thin-disk $\alpha$-viscosity parameter\citem{Shakura1973} is extremely small on such scales\citem{Goodman2003} ($\lesssim 10^{-3}$) thereby rendering angular-momentum transfer inefficient in the outer disk, hence requiring other means than disk expansion, such as outflows, to facilitate accretion.

Alternatively, the inferred truncation could reflect “disk blanketing” by Compton-thick material elevated above the disk and beyond $R_\mathrm{out}$, which may produce compact-scale line emission \citem{Williams2018,Ochmann2025,Czerny2011,Miller2025} (see middle panel of Fig. \ref{fig:options}). On such scales the BLR may form a failed wind, as disk temperatures exceed the dust-sublimation temperature\citem{Czerny2011}. However, neither this scenario nor the truncated disk option account for the significant differences between the mean and RMS spectra (Fig. \ref{fig:spec}), and would require an additional emission component that does not vary on short timescales, perhaps associated with star-formation phenomena\citem{Sirko2003}. Furthermore, these scenarios may not hold for all bright quasars for which an $\alpha\simeq 1/3$ spectral slope has been detected in polarized IR light\citem{Kishimoto2008}.

A third, more likely scenario involves the shielding of outer AD from the varying irradiating signal. Shielding may be due to an optically thick base of a conical outflow\citem{Risaliti2010} that may also explain the "BLR holiday" phenomenon\citem{Homayouni2024} (see right panel of Fig. \ref{fig:options}). Alternatively, it may be due to an AD bump or a knee that results from significant changes in the scale height of the disk atmosphere, perhaps as a result of opacity changes\citem{Hubeny2000} near $\sim R_\mathrm{out}$ where the temperature drops below $\sim 10^4$\,K. (Similar scenarios have been invoked in other contexts\citem{Lawrence2012}.) In that case, the outer AD may not appear in the RMS spectrum, which is dominated by irradiation effects over the timescales probed, but does contribute to the persistent continuum signal, thus qualitatively accounting for the difference between the RMS and the mean spectra (see Fig. \ref{fig:subset_mbb}).  Note that this scenario does not exclude slowly operating mechanisms other than central AD irradiation that lead to outer disk variability which may include, for example, changing elevation of the irradiating source between different source states, or viscous instabilities, among other options.

\noindent \textbf{Quasar physics \& phenomenology.} We find a marked difference between the underlying AD spectrum and the mean spectrum of the source, which implies that the estimation of the SMBH parameters based on single-epoch fitting of AD models is unwarranted even after host-galaxy subtraction. As Mrk\,279 does not have a particularly blue RMS spectrum\citem{Ruan2014}, effective disk truncation seen in variable light may be common, potentially explaining the "bluer when brighter" phenomenon\citem{Kokubo2014}. Further, the NUV-optical-NIR spectrum may be largely dominated by BLR emission, especially in low-luminosity sources having stronger line emission, viz. the Baldwin effect\citem{Dietrich2002,Fian2023}, thus requiring the refinement of widely used scaling relations, which are at the core of SMBH mass and spin estimation techniques\citem{Bentz2013,Davis2011}. 

The BLR template provided here for the first time offers new constraints on the physics of the BLR through its continuum emission that persists also in cases where line emission is suppressed by collisional de-excitations, or due to kinematic broadening. Such emission is dominated by the bulk of the material and hence less sensitive to metalicity, and can be used as an effective calorimeter to deduce the covering fraction of the BLR over the quasar sky. Specifically for Mrk\,279, we infer BLR radiative output that is $\lesssim 30\%$ of the ionizing luminosity. The total covering fraction may be even larger given that our model does not fully account for the line emission in the mean spectrum. Better understanding of the BLR physics is fundamental to SMBH mass estimation techniques at high-$z$, where other methods are challenging to apply, with implications for SMBH--host-galaxy co-formation and growth\citem{Vestergaard2004}.

\bibliographym{AGN}

\clearpage
\makeatletter
\renewcommand{\fnum@figure}{Extended Data Fig. \thefigure}
\renewcommand{\fnum@table}{Extended Data Table \thetable}
\makeatother
\setcounter{figure}{0}
\setcounter{table}{0}
\setcounter{footnote}{0}

\newpage

\section*{Methods}

\begin{figure}
    \centering
   \includegraphics[width=\linewidth]{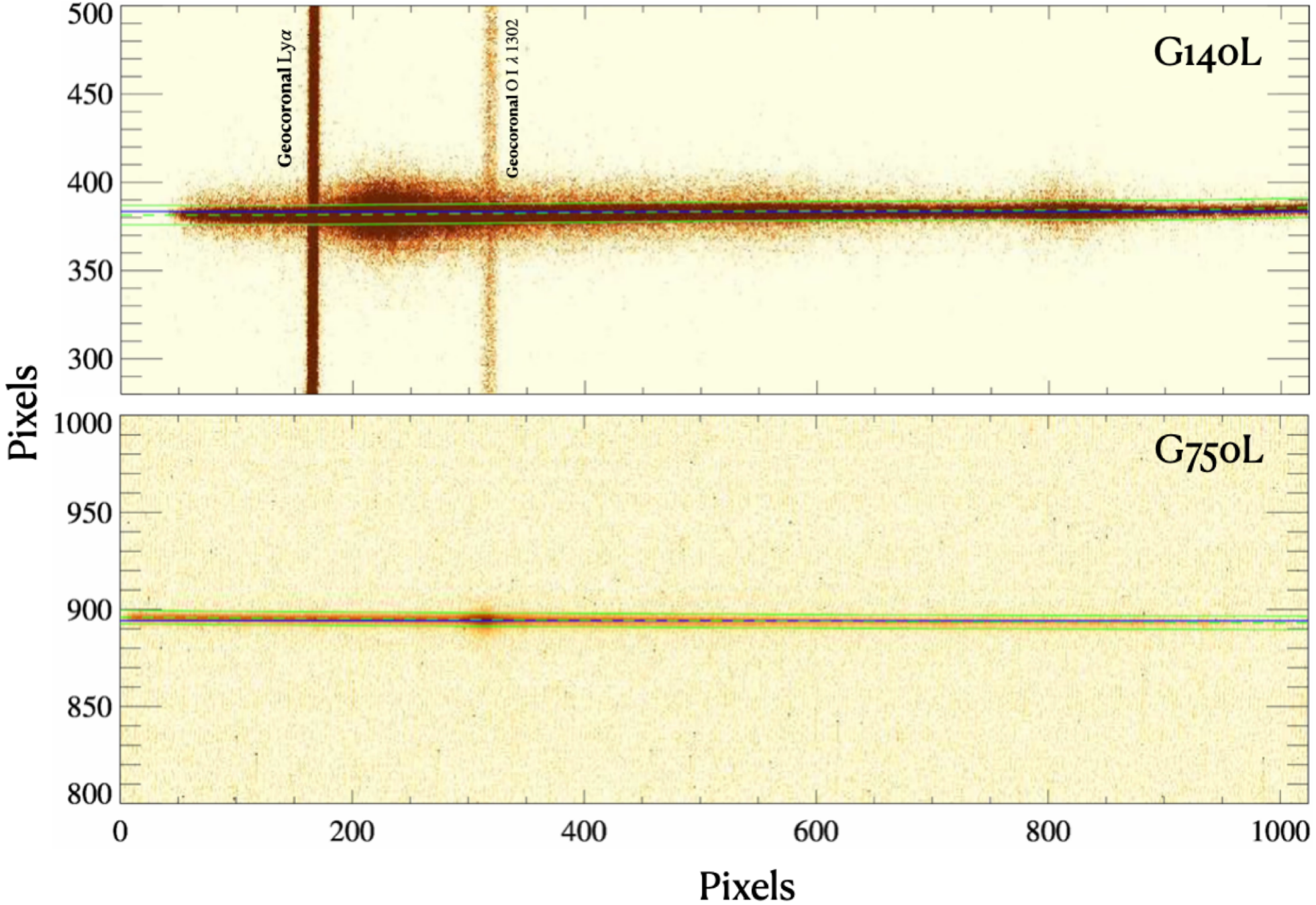}
   \caption{\textbf{Example for the two-dimensional HST/STIS spectra.} Typical STIS images obtained for each of the gratings during a single orbit. The contribution of the far-UV Geocoronal lines is marked and has been subtracted by common procedures. No extended continuum contribution of the underlying host galaxy can be seen in any of the epochs, nor in image stacks, apart from that due to the narrow [OIII] lines (in the G430L grating at $\sim 800$ pixels; not shown.}
    \label{fig:2D}
\end{figure}

\subsection*{Data acquisition \& analysis}

\noindent {\bf HST data.} We were allocated 50 orbits with HST/STIS (GO-16705). The first 47 visits were executed contiguously between 10-Nov-2022 and 24-Dec-2022, and are used here. Visits 4, 5, 19 \& 46 were lost due to a failure of guide-star acquisitions, and visits 39 \& 43 were skipped because of other priorities for the telescope. We were recompensed for those with additional 9 orbits, which were disconnected by $\gtrsim 100$\,days, and hence cannot be used for RM purposes, and are henceforth discarded. The median cadence for all the data (measured as the time elapsed between the start of consecutive observations with the G140L grating) was 1.1 days.

To place the AGN precisely at the center of the spectrograph slit's width, an ACQ/PEAKUP was performed with the 52X0.1 slit. This was expected to give centering accuracies of 0.05 times the dimension of the slit used to record spectra (see \emph{The STIS Instrument Handbook}). Changes in centering \emph{between} different slits during the same visit were expected to be $\simeq 0.005$~arcsec. For each orbit, we observed the target with the G140L grating, then the G230L, G430L and G750L gratings.  An example of the 2D image obtained for some of the gratings in a single orbit is shown in extended Data Fig.~\ref{fig:2D}. Carefully inspecting the two-dimensional data, any subdominant extended emission is confined to a very narrow wavelength range corresponding to the narrow [OIII] line emission at around $5100\angstrom$, and its contribution to the one-dimensional spectra can be safely ignored.  Therefore, any contamination of the continuum emission by Mrk\,279 host galaxy is comparatively negligible.

\begin{figure}
    \centering
   \includegraphics[width=0.98\linewidth]{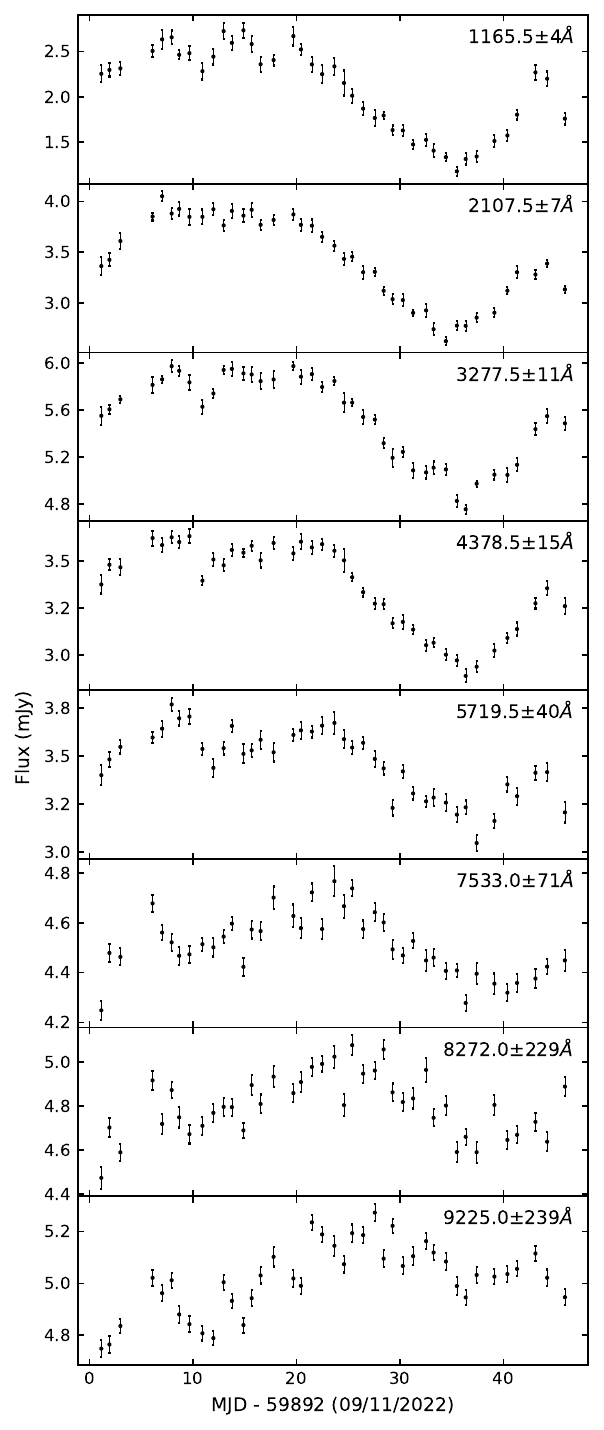}
   \caption{\textbf{Optimally binned HST/STIS light curves for Mrk\,279.} Panels show examples for light curves spanning the UV-optical range. The spectral bin size increases with wavelength due to the reduced signal-to-noise combined with lower variability amplitudes at longer wavelengths. Non monotonic variability pattern is observed, which is conducive to RM analysis. A few HST observations taken  $\sim 6$ months apart are not shown, as they cannot be used for RM.}
    \label{fig:HST_LCs}
\end{figure}

\begin{figure*}
    \centering
   \includegraphics[width=0.98\linewidth]{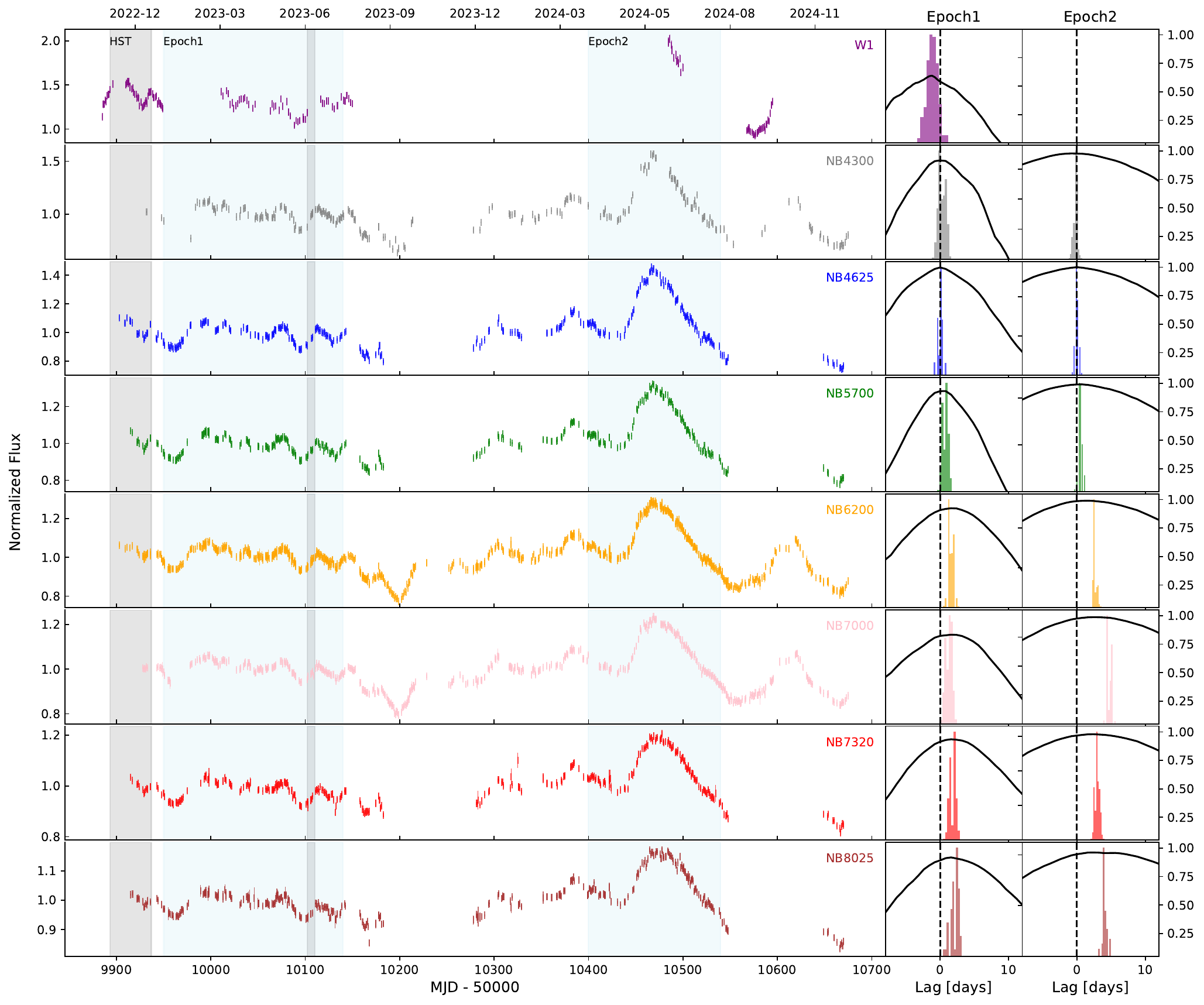}
   \caption{\textbf{Photometric lightcurves for Mrk\,279.} Left panels show the light curves for the broadband UVW1-{\it Swift} as well as the narrowband data collected at the Wise Observatory. Gray shaded epochs mark the overlap with the (split) HST campaign. Light shaded blue regions mark two epochs of interest with different variability patterns (see text). Rightmost columns show the cross-correlation function between the light curve at 4625\AA\ and the other bands for the two distinctive epochs. Histograms show the cross-correlation centroid distribution following our scheme for error estimation on the deduced lags and the black line is the correlation function.}
    \label{fig:NB_LCs}
\end{figure*}

Wavelength calibration data (WAVECALs) were not executed for many of the visits in order to maximize exposure times, and for these visits the exposure times were 600, 200, 200 and 100 sec for the four gratings in increasing wavelength order, respectively.  The 0.2 arcsec wide slit was used for the MAMA spectra (G140L and G230L), while the 52X0.2E1 aperture was used for the CCD data (G430L and G750L), the latter being a ``pseudo-aperture'' which allows a target to be placed closer to the CCD readout area instead of the geometrical center of the aperture. This minimized losses from Charge Transfer Inefficiences (CTIs). As spectrophotometric accuracy was always more important than spectral resolution, the use of apertures leading to the highest spectral resolution was not needed. For the MAMA spectrographic modes, the Mode Selection Mechanism was switched off for the duration of the program, to avoid shifting the projection of the spectra to different positions on the detector.

For datasets where no WAVECALs are taken contemporaneously, the STScI pipeline calibration does not extract 1D spectra. As most of our spectra were obtained without WAVECALS, we first ran version 3.4.2  of  \textsc{calstis} provided with the Python package \textsc{stistools}. We associated each dataset with one of the few WAVECALs we did obtain that was closest in time to the observation, and extracted 1D spectra accordingly. Default parameters for the extraction boxes were used, as the conversion of counts to flux relies on corrections for the fraction of encircled energy in an extraction box at each wavelength, and these are only known for a set of default values (see \S5.5 of the \emph{STIS Data Handbook} for more details.) To see if the lack of WAVECALs had degraded the wavelength calibration of our data, we performed a pixel cross-correlation on the full wavelength range of each spectrum obtained for a particular grating, and also looked for shifts in the peaks of emission lines in the spectra. The shifts measured were negligible. 

In addition, we used the \textsc{stis\_cti} 
script\footnote{\href{https://github.com/spacetelescope/stis_cti}{github.com/spacetelescope/stis\_cti} } 
to correct for CTIs in the STIS CCD. Comparisons between corrected and uncorrected spectra showed no differences in the fluxes of the spectra above 4000~\AA, most likely due to the selection of the 52X0.2E1 aperture mentioned above.

To construct the combined spectrum for every visit, we merged the four spectral segments. In the overlapping regions, flux and error values from the lower-resolution segment were interpolated onto the higher-resolution wavelength grid. Then we applied a weighted average to produce a continuous spectrum. Outliers were also removed. All spectra were converted to milli-Jansky units (mJy) and corrected for foreground Galactic extinction. The extinction correction was applied using the extinction law from \citemet{1989Cardelli} for the Milky Way, with $R_V =3.1$ and scaled to the extinction value for Mrk~279, E(B-V)$=$0.014\citemet{2011Schlafly}. Figure~\ref{fig:spec} shows the observed mean HST spectrum for all visits. Fringing due to detector interference is visible in the NIR, with a characteristic wavelength scale of $\sim$50\AA.

The extraction of light curves used optimal spectral binning, which adapts to the local signal-to-noise level via the normalized von Neumann mean square of successive differences (MSSD) measure, $\hat{\delta}^2\equiv \delta^2/2\sigma^2$ (here $\sigma^2$ is the light curve variance, and $\delta^2$ is the MSSD\citemet{vonNeumann1941}), which approaches unity for noisy data, as is the case for our natively binned spectra above 8000\AA. The resulting optimally binned spectra, which correspond to the condition $\hat{\delta}^2 \le 0.5$, are shown in Fig. \ref{fig:spec}, with some of the resulting lighcurves shown in extended data Fig. \ref{fig:HST_LCs}. A relevant quantity is the excess variance of the light curve, ${\sigma_{XS}}^2$, which quantifies the second moment of the flux distribution (i.e. the RMS) after subtracting, in quadrature, the contribution of mean square of measurement uncertainties, $\left < \Delta^2 \right >$, to the variance \citemet{Vaughan2003}, such that ${\sigma_{XS}}^2\equiv {\sigma}^2-\left < {\Delta}^2 \right >$. The result for $\sigma_{XS}(\lambda)$ is shown in Figure \ref{fig:spec}, and is termed the RMS spectrum.

\vspace{0.1in}

\noindent {\bf Swift data.} Mrk\,279 was observed on multiple occasions with \textit{Swift}, and the full analysis of the X-ray and photometric UV light curves is deferred to a forthcoming publication. Here we analyze the data for the UVW1 band at $\sim 2600\angstrom$, which is sensitive to a spectral range for which our HST observations indicate little variance due to diffuse BLR emission (mostly due to iron blends and the broad MgII emission line) over the relevant timescales. We analyzed all observing epochs which were contemporaneous with our NB ground observations (see below), and for which the cadence and duration are conducive to RM. 

We generated the light curve using the \texttt{uvotmaghist} tool of HEASOFT which extracts count rates from extensions of each image based on the regions provided, and converts it into magnitude and flux. The \texttt{uvotmaghist} script requires the image \textsc{fits} file of the source along with the corresponding exposure file. We also provide the source and background region files and run the script by setting the skip\_bad keyword, which enables the removal of bad images. Corrupted images in which the source appears stretched were manually removed. The source region is of $5^{\prime \prime}$ radius where as the background is taken as a source-free region of $20^{\prime \prime}$ radius. The typical cadence for the resulting light curve is 3\,days.

\vspace{0.1in}

\noindent {\bf Narrowband data.} Photometric observations were carried out between November 2022 and November 2024 using two telescopes located at the Wise observatory, which is in the Negev desert, in the south of Israel:  the Centurion 18inch telescope (C18 Telescope \citemet{2008Brosch}) and the newly commissioned Haifa 0.8\,m telescope (hereafter H80). The C18 telescope is equipped with a KAF-8300 photometric system with a pixel size of 0.882\arcsec and the H80 telescope was equipped with a KAF-6303 camera having a pixel size of 0.53\arcsec. We observed the source using narrow band (NB) filters centered at the wavelengths 4300, 4625, 5700, 6200, 7000, 7320 and 8025\AA. These filters have typical bandpasses of order $100\angstrom$, and were selected to avoid strong line features at the redshift of Mrk\,279 (see Fig. \ref{fig:spec}).

To extract the light curve, we applied aperture photometry using the {\sc daophot} IRAF package\citemet{daophot1987}. The chosen aperture is 7\arcsec, which corresponds to a radius of 4 pixels for the C18 data set. As the pixel size is smaller for the H80 data set, we used an aperture radius of 6 to 7 pixels, averaging between the two analyses. To construct normalized light curves, we use non-variable objects in the field of view with magnitudes similar to Mrk\,279. After removing outliers, we averaged the individual exposures taken per night (typically five). Nightly flux uncertainties were estimated by combining the intranight scatter with the mean of the individual photometric error variances, ensuring that both measurement noise and residual systematics are included. Observations with the NB6200 filter were obtained with both telescopes, and their light curves matched using von Neumann's MSSD measure that, upon minimization, sets the relative normalization.  

\begin{figure}
    \centering
    \includegraphics[width=0.98\linewidth]{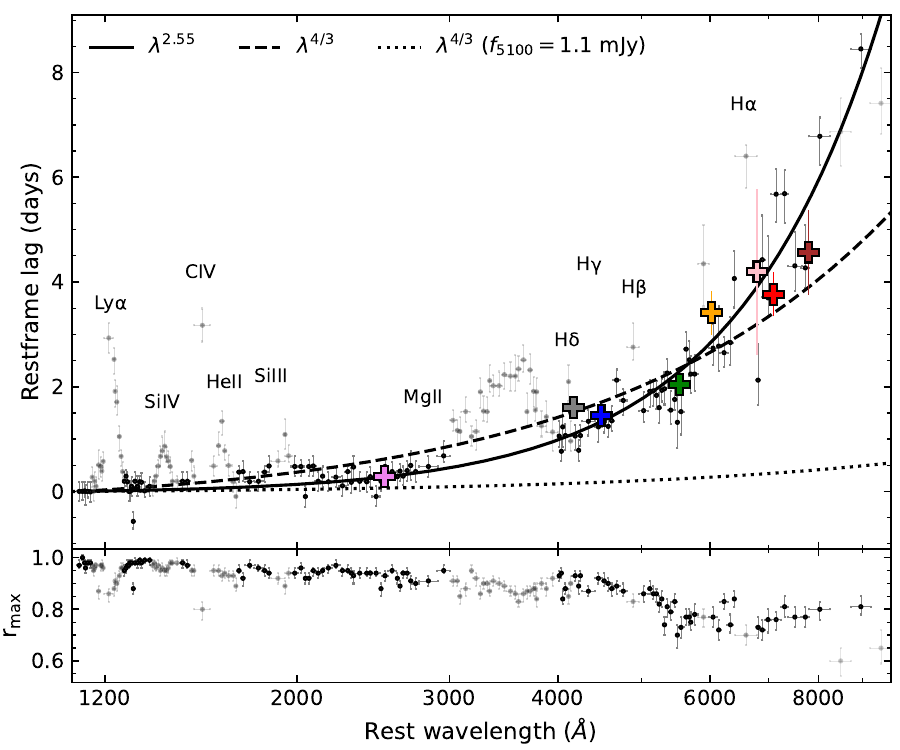}
    \caption{\textbf{Interband time-delays}. HST observed lags (black points) relative to the pivot emission at $\lambda_{0,\rm rest}=1165$\AA. Photometric reverberation lags are over-plotted as colored crosses. The delays increase toward longer wavelengths, but the best-fit power-law model (solid black line) deviates from standard irradiated–disk predictions in both shape and normalization. The dashed line shows the best-fit power-law model with a fixed exponent of $\beta=4/3$, as expected for a standard thin accretion disk while the dotted line shows the theoretical delay curve scaled to the Mrk~279 AD optical flux of 1.1 mJy at 5100\AA~($L_{5100}=1.5\times 10^{43}\mathrm{erg~s^{-1}}$). Semi-transparent symbols indicate wavelengths strongly affected by BLR emission and are excluded from the lag-spectrum fit; these regions show systematically longer delays. The bottom panel shows that wavelengths dominated by BLR emission also exhibit lower Pearson correlation coefficients.}
    \label{fig:pearson}
\end{figure}

\begin{figure*}
    \centering
    \includegraphics[width=0.98\linewidth]{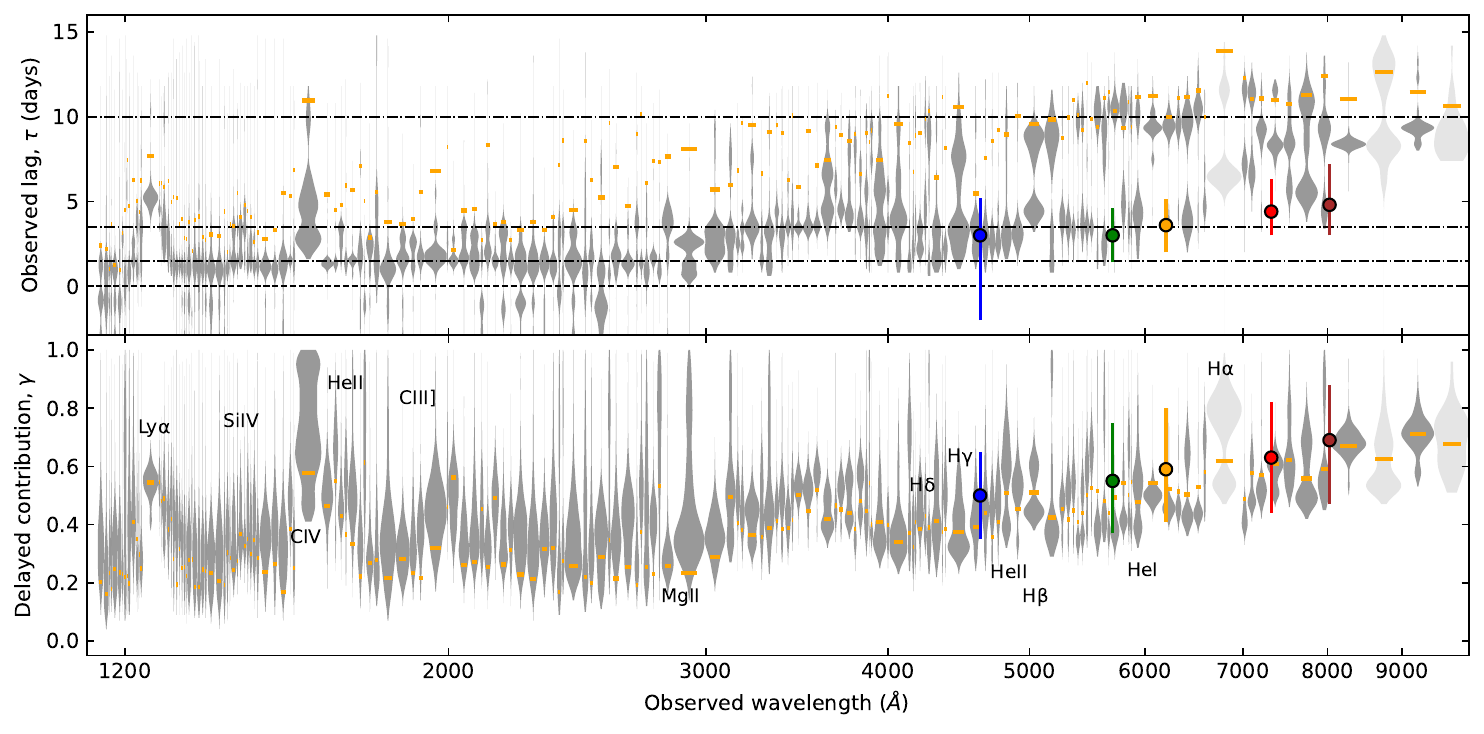}
    \caption{\textbf{Bivariate RM analysis of the HST data}. The observed time delays, $\tau$ (top) and the fraction of the delayed component to the varying flux, $\gamma$ (bottom) as a function of the observed wavelength. Each violin shaped symbol portrays the probability density distribution of the parameters that maximize the correlation-function as obtaind by our flux-randomization scheme. The mean values of the distributions obtained with \textsc{JAVELIN} in photometric mode are overplotted as horizontal orange bars. Colored circles mark the results obtained with the photometric narrow-bands in respect to the \textit{Swift} UVW1 band.}
    \label{fig:biv_delays}
\end{figure*}

The final photometric light curves for all filters spanning two years are presented in extended Data Fig.~\ref{fig:NB_LCs}, and the HST observing periods are marked as gray shaded areas. The HST observing period overlaps for about 15 days at the beginning of the photometric observations and then shortly in June 2023. We additionally define two epochs of distinct light curve behavior -- epoch~1 (MJD 59950-60140) and epoch~2 (MJD 60400-60540)  -- whose analysis is outlined below (see light shaded regions in extended Data Fig.~\ref{fig:NB_LCs}).

Absolute flux calibration of the light curves was performed using objects within the field of view, which are contained in the PanSTARRS catalog. For these, we interpolated the flux of the $griz$ data using a black-body fit. The host-galaxy contribution within the aperture is clearly detected by comparing the photometric signal to the host-free HST spectrum (see Fig.~\ref{fig:spec}). In contrast, the RMS derived for the photometric data is in good agreement with the corrected HST RMS spectrum $F_{\nu}^{\rm cRMS}$, therefore the host-galaxy contribution does not affect the results presented here.

\subsection*{Reverberation mapping}

Reverberation mapping (RM) assumes a causal, linear relation between the driving light curve at some observed wavelength, $\lambda_0$, whose light curve is $F_\nu(\lambda_0,t)$, and the driven light curve at an observed wavelength, $\lambda$, $F_\nu(\lambda,t)$ such that a model of the form, $F_\nu^\mathrm{model}(\lambda, t)=\int F_{\nu}(\lambda_0,t-\tau) \psi (\lambda, \tau)d\tau$, is often employed\citem{Cackett2021}, where $\psi$ is the transfer function (TF). Departures from linearity have been reported\citemet{Goad2016}, suggesting that the proxy used to model the driving (ionizing) light curve is not always appropriate. However, in this work we assume linearity due to the lack of clear evidence to the contrary during our campaign. 

The TF depends on the properties of the region through which the signal reverberates, which may be multi-zone, as well as on the wavelength chosen to trace the echo, which may include continuum and/or line emission. A parameterized, physically motivated form for $\psi$ is often assumed (see below), and the  best agreement between the model and the data is sought, typically quantified by the Pearson correlation coefficient or by a maximum-likelihood approach employing Bayesian statistic.

\noindent {\bf Single-zone models.} In its simplest form, RM assumes a TF of the Dirac $\delta$-function form, leading to the commonly used cross-correlation analysis, whose recovered delay is a proxy to the first moment of the true TF \citem{Cackett2021}. Non-trivial single-zone parameterized TFs -- e.g. of a top-hat form -- are used by forward modeling techniques, such as {\sc javelin}\citemet{Zu2011}. Applying either of these schemes to measure time delays across the UV-optical band, while taking $\lambda_{0}=1165\pm5$\AA\ as the driving light curve, results in monotonically increasing delays with wavelength for epoch-1 and epoch-2, with the average delays, shown in extended Data Fig.~\ref{fig:pearson}, being consistent with single-zone RM of the \textit{HST} data. We do not use single-zone RM implementations, which are tailored to specific scenarios\citemet{Starkey2016} that are less relevant to the physics explored here.

Quantitatively, epoch-2 exhibits longer delays beyond $\simeq 6000\angstrom$. In light of previous findings for Mrk\,279,\citem{Chelouche2019}, we trace the difference, by means simulations, to the partial contribution of a delayed component at $\sim 10$\,light days from the source at this spectral band (see text), which is not clearly detected in epoch-1, but has a more significant effect on the cross-correlation function in epoch-2, resulting in longer delays. In particular, simulations show that single-zone models cannot account for the different delays between the epochs, thereby supporting a bi-zone interpretation (see below).

\noindent {\bf Bi-zone analyses.} The main approach considered in this work is that of two distinct zones that can contribute to the signal across the UV-optical band with the exception of the signal at $\lambda_0=1165\pm5$\AA, which is assumed to trace the driving signal, i.e. pure AD emission at zero lag. This assumption is consistent with models that predict a small relative contribution of the BLR at $\lambda_0$, and is further supported by our findings (see Fig. \ref{fig:BLR}) and the narrow auto-correlation function of the light curve in this waveband. The light curves at $\lambda \ge \lambda_0$ are modeled as 
\begin{multline}
F_\nu^\mathrm{model} (\lambda,t; \tau_c, \tau, \gamma)= \\ (1-\gamma(\lambda))F_\nu(\lambda_0,t-\tau_c(\lambda))+\gamma(\lambda) F_\nu(\lambda_0,t-\tau(\lambda)),
\label{bizone3}
\end{multline}
where $\tau_c$ is the time-delay associated with an irradiated AD,  and $\tau$ is the time-delay associated with the more extended BLR component, which is known to contribute to continuum and line emission in AGN\cite{Cackett2018}, and specifically in Mrk\,279 \citem{Chelouche2019}. The parameter $\gamma$ stands for the relative contribution of the BLR component to the signal ($0 \leq \gamma \leq 1$). All three model parameters are, in principle, wavelength dependent\cite{Fian2023}.

The best agreement between the model and the data is achieved by maximizing the Pearson correlation coefficient, which is given by:
\begin{multline}
\rho_e(\tau,\tau_c)= \\ \sqrt{\frac{{\rm CCF}^2(\tau_c)-2{\rm CCF}(\tau_c){\rm CCF}(\tau){\rm ACF}_c(\tau-\tau_c)+{\rm CCF}^2(\tau)}{1-{\rm ACF}_c^2(\tau-\tau_c)}}
\label{pearson}
\end{multline}
with
\begin{equation}
    \gamma(\tau,\tau_c)=\frac{{\rm CCF}(\tau_c){\rm ACF}_c(\tau-\tau_c)-{\rm CCF}(\tau)}{[{\rm CCF}(\tau)+{\rm CCF}(\tau_c)][{\rm ACF}_c(\tau-\tau_c)-1]}.
    \label{gamma}
\end{equation}
The above expressions were derived from multivariate correlation analysis\citemet{Zucker1994}, and expand previous implementations for RM\citemet{Sobrino2025}. $\mathrm{ACF_c}()$ stands for the auto-correlation of the driving light curve, $F_\nu(\lambda_0,t)$ while $\mathrm{CCF}()$ is the cross-correlation function, as per the usual definition in RM.

The data quality does not warrant full exploration of the three-dimensional parameter space, and much of our RM analysis assumes that the AD signal varies nearly coherently across the wavelength range probed (extended Data Fig. \ref{fig:biv_delays}). This is indeed consistent with model expectations for the optical disk size, whose light crossing time is below our cadence. Setting $\tau_c=0$ in equation \ref{bizone3}, the formalism is identical to previous bivariate RM implementations\citemet{Sobrino2025}, and allows us to verify the results using the {\sc javelin} code\citemet{Zu2016}. Finite $\tau_c$ values are discussed below.

\subsection*{Spectral bias mitigation}

The shape of $F_\nu^\mathrm{AD}(\lambda)$ exhibits a gradual and significant change of slope at $\lambda \gtrsim 3000\angstrom$, and a key question is whether the AD spectral slope at UV energies might actually extend to the NIR, and that observational biases -- particularly in the estimation of the RMS spectrum and of $\gamma(\lambda)$ -- might lead to an apparent spectral break. 

Potential biases in our RMS slope determination may be hinted by the fact the long-term NB data leads to a somewhat flatter RMS slope in the optical range compared to that deduced from the HST data. Randomly trimming the NB data at various sections of the light curve to match the duration of the HST campaign naturally leads to a scatter, with a general tendency for bluer RMS spectra. We trace this trend to a subtle effect related to destructive interference between the driving signal $F_\nu(\lambda_0)(t)$, and a signal of a diffuse hence delayed component. We correct for this effect by multiplying the HST RMS spectrum at wavelength $\lambda$ by the ratio of the RMS of the driving signal at $\lambda_0$ to the RMS of the combined simulated signal via Eq.~\ref{bizone3} (using the solutions for $\tau(\lambda),~\gamma(\lambda)$). We find that the effect can artificially reduce the RMS by as much as 30\% in the optical range where $\tau$ is of order the variability timescale, and $\gamma\sim 0.5$. The corrected RMS signal is shown in Fig.~\ref{fig:spec}, and is referred to throughout the paper as the RMS spectrum.

A second potential bias results from our assumption that there exists a coherently varying component across the full UV-optical-NIR range, while an irradiated thin disk giving rise to the optical source luminosity should exhibit a time-delay of $\gtrsim 0.7$\,day across the wavelength range covered, which is of order the cadence. To this end, we reanalyzed the data using the model defined in equation \ref{bizone3}, and the RM formalism defined in equations \ref{pearson},\ref{gamma}, after assuming that $\tau_c=\tau_{c,0}[ (\lambda/\lambda_0)^{4/3}-1]$ for $\tau_{c,0}\in[0.5,5]$ (see extended Data Fig.~\ref{fig:pearson}). Comparing the $\gamma(\lambda)$ values recovered using this model to those recovered using $\tau_c=0$, reveals only subtle differences for $\tau_{c,0}\lesssim 2$\,days. For larger values, the recovered BLR spectrum shows a less pronounced RRC, and indistinguishable humps and troughs emerge in $F_\nu^\mathrm{AD}(\lambda)$ leading us to conclude that the decomposition in this case is erroneous, and that the disk is more compact than assumed. 

\subsection*{Physical modeling}

\begin{figure}
    \centering
   \includegraphics[width=0.98\linewidth]{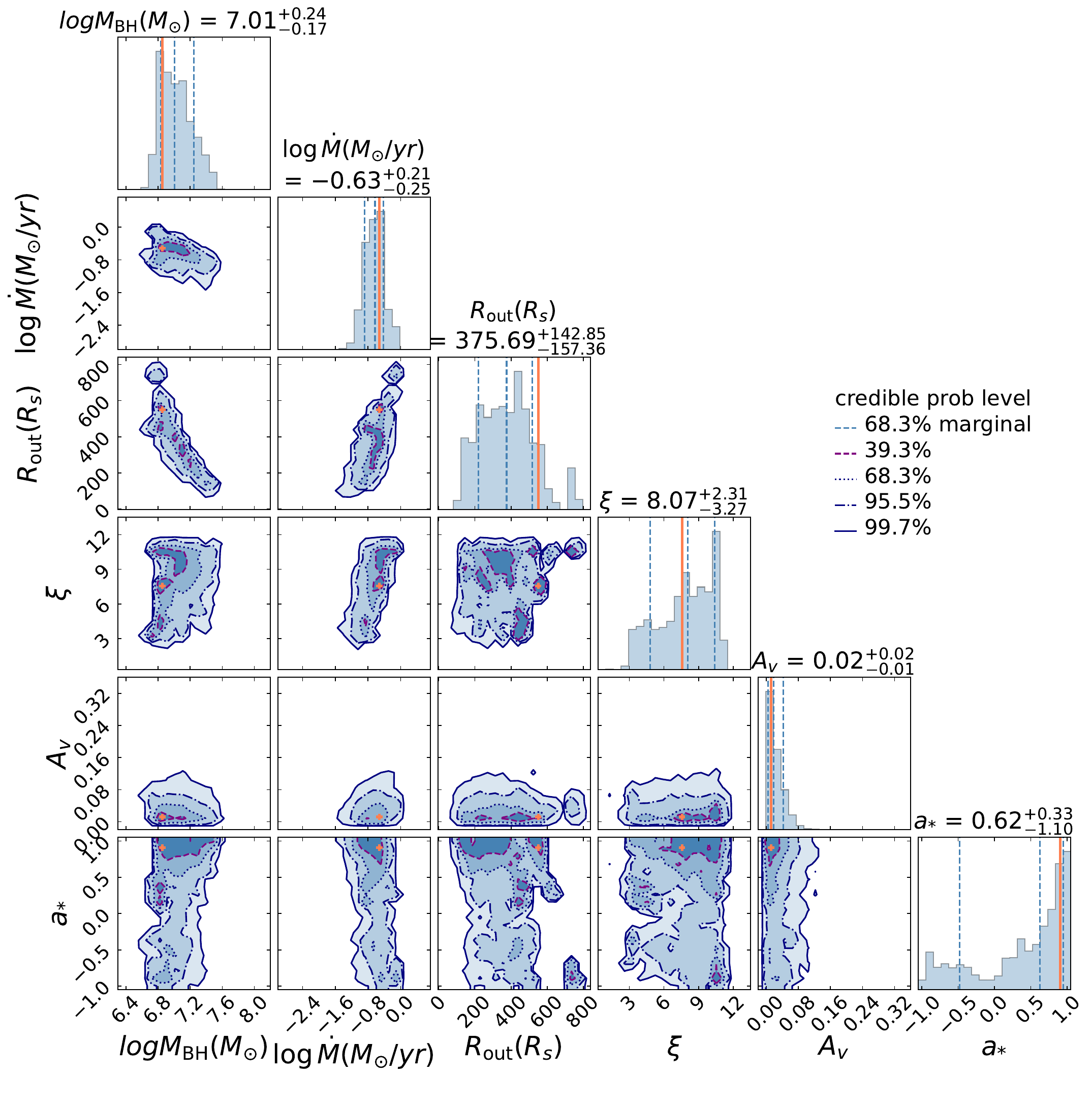}
   \caption{\textbf{Constraints on the AD parameters using a maximum likelihood approach.} Corner plot of the posterior for the six–parameter BB accretion–disk model. Diagonal panels show the 1-D marginals; vertical lines mark the posterior median (blue) and the maximam likelihood (orange). The values of the posterior median with the corresponding errors are labeled.}
    \label{fig:corner}
\end{figure}

{\bf AD emission.} We assume the thin-disk approximation\citem{Shakura1973} to model the continuum emission from the AD, whereby gravitational energy dissipation and viscous heating are locally thermalized and radiated from the disk surface. We do not attempt to resolve for the vertical structure of the disk and quantitatively account for radiative transfer effects through the disk atmosphere, nor do we model the effect of irradiation on bowl-shape disk geometries\citemet{Kollatschny2011,GoadKorista2012}, which could lead to deviations from thin-disk emission models. Instead we assume two simple model variants: 1) pure blackbody emission, and 2) a modified black-body approximation, which was calibrated by detailed modeling\citemet{Done2012}, and effectively accounts for the hardening of the emitted radiation by scattering off hot electrons in the disk's atmosphere. Lastly, we use the {\sc agnspec}\footnote{\url{https://github.com/jhmatthews/agnspec_grids}} set of pre-calculated models\citem{Hubeny2000} to test for the effect of more realistic radiative-transfer through the disk atmosphere.

We follow the zero-torque condition at the innermost stable corotation orbit (ISCO), and allow for co-rotating and counter-rotating ADs with respect to the SMBH spin\citemet{Wang2019}, $a_\ast$. We further allow for an outer AD cutoff radius at $R_\mathrm{out}$. Our model is therefore set by four  parameters $M_\mathrm{BH},\dot{M},a_\ast$, and $R_\mathrm{out}$.  The angle of inclination of the disk is another factor of the problem, as is a factor which translates between the total AD signal and its RMS version; the latter is the dataset used for fitting purposes. As the two factors are degenerate, we define a common parameter to both, $\xi$. Lastly, we allow for reddening in the source assuming a Galactic extinction curve, which is parameterized by the visual extinction, $A_V$.

\begin{figure}
\centering
\includegraphics[width=0.98\linewidth]{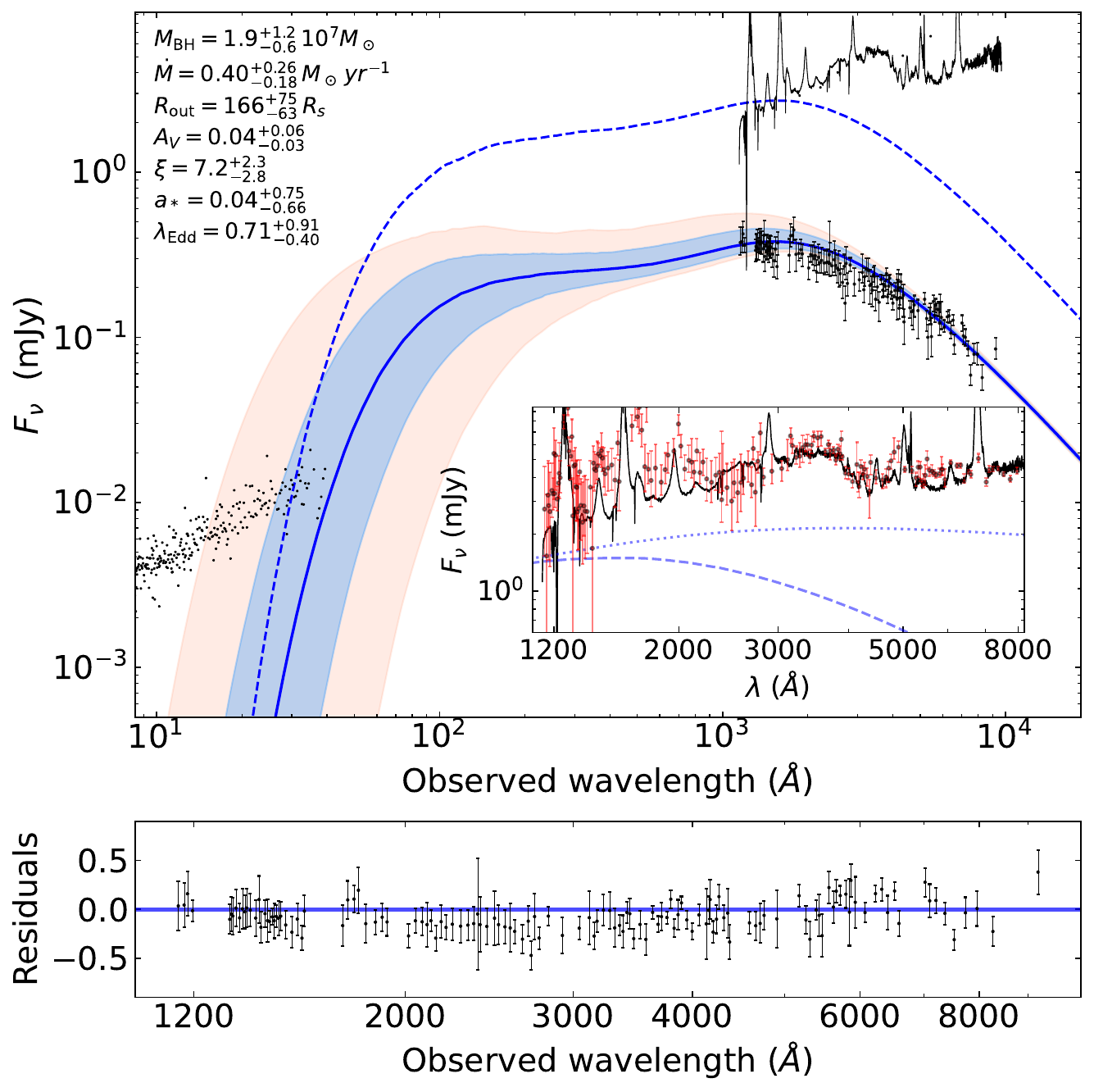}
\caption{\textbf{Accretion-Disk models for the non-delayed continuum component.} Same as Fig.~\ref{fig:subset_mbb} for the modified black-body models.}
\label{fig:subset_mbb2}
\end{figure}

\begin{figure}
    \centering
   \includegraphics[width=0.98\linewidth]{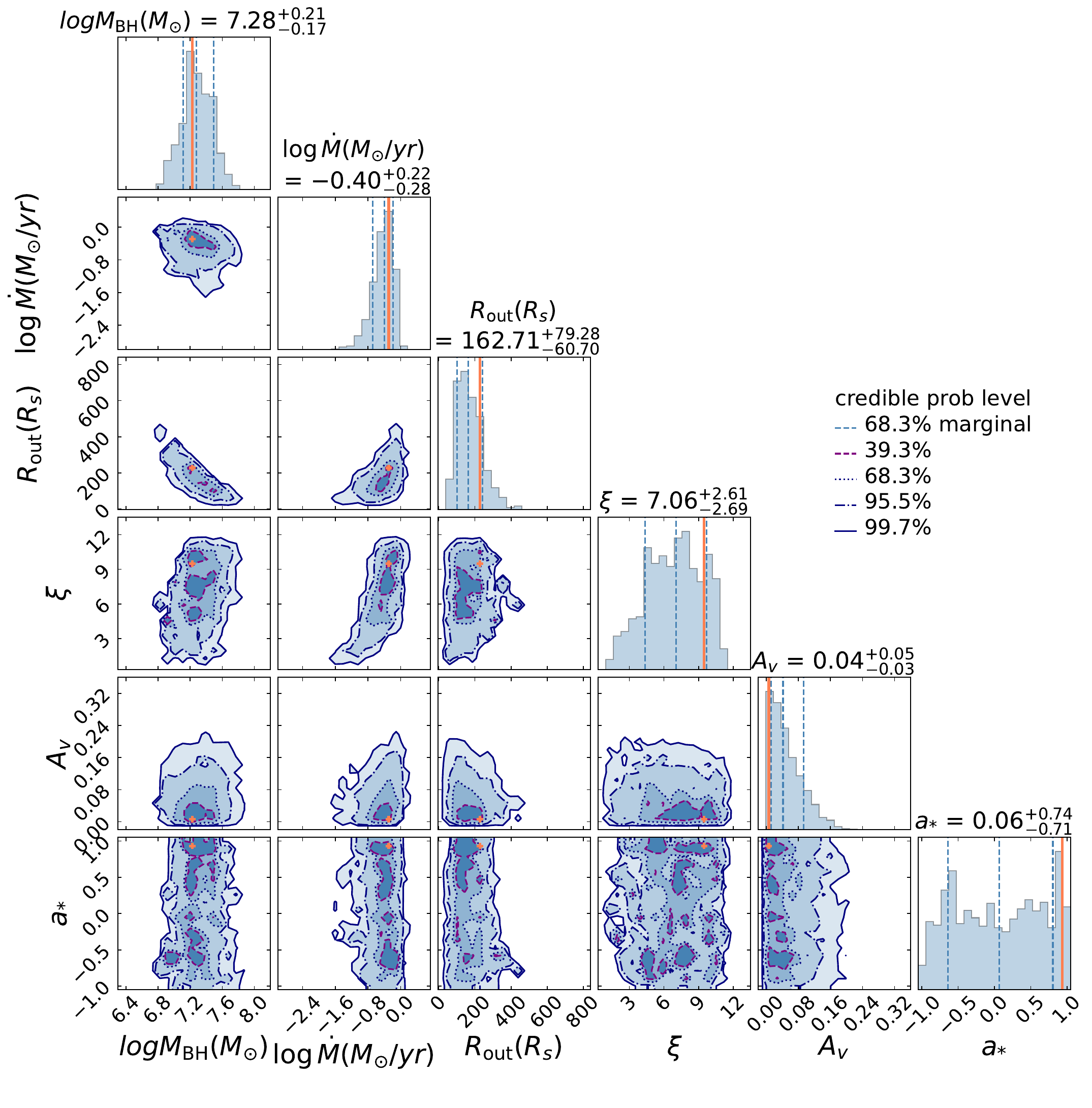}
   \caption{\textbf{Constraints on the AD parameters using a maximum likelihood approach.} Same as Extended Data Fig.~\ref{fig:corner} for the modified black-body models.}
    \label{fig:corner2}
\end{figure}

We use the nested sampling Monte Carlo algorithm MLFriends \citemet{buchner16, buchner19}, as implemented in the UltraNest\footnote{\url{https://johannesbuchner.github.io/UltraNest/}} package\citemet{buchner21} to scan the six-dimensional parameter space and search for an optimal solution. The analysis employed 600 live points and a slice sampler with 20 steps. We assumed a gaussian prior distribution for the SMBH mass $\mathrm{Log}(M_\mathrm{BH}/M_\odot)=7.5\pm0.3$ based on previous RM results\citem{Williams2018} and uniform prior distributions for the rest of the parameters: $\mathrm{Log}\dot{M} (\mathrm{M_\odot~yr^{-1}})\in[-3,0]$, $a_\ast\in[-1,1]$ and $\xi \in [1,10]$. The upper bound on $\xi$ assumes that the AD is most likely inclined to our line-of-sight by no more than $60^\circ$, and the ratio between the mean and RMS short-wavelength emission, which is dominated by the AD, is $\simeq 5$. We further set the prior $R_\mathrm{out}<10^3R_s$, which is never reached by any of the models. Lastly, the visual extinction satisfies $A_V\geq 0$. The results are shown for standard (modified black body) models in extended Data Fig.~\ref{fig:corner} (extended Data Figs. \ref{fig:subset_mbb2},~\ref{fig:corner2}).

\noindent {\bf BLR emission.}  We model the emission assuming radiation pressure confined clouds\citem{Baskin2014} (radiation pressure due to photon scattering in optically thick line cores is neglected). The ionizing continuum was taken from our best-fit standard-AD emission model, to which X-ray emission was added following the average spectrum measured by \textit{Swift} and shown in Fig.~\ref{fig:subset_mbb}. As the cloud is situated within the sublimation radius, dust-free media was assumed with the relative metal composition appropriate for the central regions of quasar hosts\citemet{Hamann1993} with a metalicity of $4Z_\odot$, where $Z_\odot$ is the solar metalicity. Specifically, we consider H:He:C:N:O:Mg:Si:Fe=0.0:-0.94:-3.38:-3.28:-2.57:-3:76:-3.77:-4.53 (abundances by number in log units relative to hydrogen).

We use {\sc Cloudy\, 17.03} photo-ionization code\citemet{Cloudy} to self-consistently calculate the structure and thermal state of a (one-dimensional) cloud by solving for the hydrostatic equilibrium  of each layer\citem{Baskin2014}. The density at the illuminated surface of the cloud was chosen such that the cloud reaches a temperature of order the Compton temperature, which is at $\gtrsim 10^6$\,K, but remains geometrically thin so that its structure and hence its spectrum are insensitive to particular boundary condition assumed, and hydrostatic equilibrium may be attained over dynamical times \citem{Fian2023}. We verified that the reflected emission from the illuminated side of the cloud converges between iterations, and associate this emission with the BLR spectrum. We assume spectral broadening by convolving the synthetic spectrum with a Gaussian kernel whose dispersion is given by $c~\mathrm{sin}(\theta)\sqrt{R_S(M_\mathrm{BH})/r_\mathrm{BLR}}\simeq 3600\,\mathrm{km~s^{-1}}$ ($c$ is the speed of light) for an inclination angle $\theta=30^\circ$.\citem{Williams2018}. 

Our BLR model places three distinct clouds at the distances implied by our bivariate RM analysis: 1.5, 3.5, and 10\,light days with mutual shielding ignored. The contribution of each cloud to the total BLR spectrum is independently weighed by a factor $w_i$, such that $F_\nu^\mathrm{BLR}=\sum_{i=1}^3 w_iF_{\nu,i}^\mathrm{BLR}$. An optimal solution is sought assuming uniform priors on $w_i$ with the total normalization set by the data. The solution implies $\sim 90$\% of the signal is associated with the most compact BLR component. The contribution of the more extended BLR components increases with wavelength, and is especially noticeable at $>5000\angstrom$. 

Centroid time-delay predictions for our BLR model are defined by $\tau_\mathrm{BLR}^\mathrm{model}(\lambda)=\sum_{i=1}^3\tau_{\mathrm{BLR},i}^\mathrm{model} w_i F_{\nu,i}^\mathrm{BLR}/\sum_{i=1}^3w_i F_{\nu,i}^\mathrm{BLR}$, where $\tau_i$ is the light crossing times per cloud location. The predicted delays are shown in Fig. \ref{fig:BLR}. Here too, the gross features of the observed time-delay spectrum (extended data Fig. \ref{fig:biv_delays}) are adequately traced by the model: increasing continuum time-delay with wavelength. A more complete BLR model, which accounts for emission-line and continuum delays is deferred to a later publication.

\section*{Data availability}
The data used in this study were obtained as part of HST program ID 16705, whose spectra are
available from the \href{https://mast.stsci.edu/portal/Mashup/Clients/Mast/Portal.html}{Mikulski Archive for Space Telescopes} (MAST) at the Space Telescope Science Institute, which is operated by the Association of Universities for Research in Astronomy, Inc. Data from the Swift observations are publicly available from NASA's \href{https://heasarc.gsfc.nasa.gov/cgi-bin/W3Browse/w3browse.pl}{High Energy Astrophysics Science Archive} (HEASARC). 
NB lightcurves are available through \href{https://zenodo.org}{Zenodo}.


\bibliographymet{AGN}

\section*{Acknowledgements}

We are indebted to Dan Welty for assisting in the meticulous planning of the HST/STIS observations of Mrk\,279. The authors thank Nick Stone and Shmuel Gilbaum for stimulating discussions. This research has been partly supported by the Israeli Science Foundation (1650/23), and by NASA grant number 16705 from the Space Telescope Science Institute. The Computations used high-performance computing facilities at the University of Haifa, which are supported by a grant from the Israeli Science Foundation (grant 2155/15) and the planning and budgeting committee (VATAT).

\section*{Author information}

\subsection*{Affiliations}
\noindent
\hypertarget{inst:Haifa}$^{1}$Department of Physics, Faculty of Natural Sciences, University of Haifa, 199 Abba Khoushy Ave., Haifa 3498838, Israel
\\
\hypertarget{inst:HCTPA}$^{2}$Haifa Center for Theoretical Physics \& Astrophysics, University of Haifa, 199 Abba Khoushy Ave., Haifa 3498838, Israel
\\
\hypertarget{inst:Princeton}$^{3}$Department of Astrophysical Sciences, Princeton University, Princeton 08544, USA
\\
\hypertarget{inst:TAU}$^{4}$School of Physics and Astronomy and Wise Observatory, Raymond and Beverly Sackler Faculty of Exact Sciences, Tel-Aviv University, Tel Aviv 610101, Israel
\\
\hypertarget{inst:Gottingen}$^{5}$Institut f\"{u}r Astrophysik und Geophysik, Universit\"{a}t G\"{o}ttingen, Friedrich-Hund Platz 1, G\"{o}ttingen D-37077, Germany
\\
\hypertarget{inst:INAF}$^{6}$INAF – Osservatorio Astronomico di Trieste, via G.B. Tiepolo, 11, I-34143 Trieste, Italy 
\\
\hypertarget{inst:Bochum}$^{7}$Faculty of Physics and Astronomy, Astronomical Institute (AIRUB), Ruhr University Bochum, Bochum 44780, Germany\\
\hypertarget{inst:Oranim}$^{8}$Department of Mathematics and Physics, University of Haifa at Oranim, Kiryat Tivon 3600600, Israel
\\

\subsection*{Author contributions}
DC conceived the project, wrote the proposal, oversaw the analysis, and wrote the paper. CSF carried out the analysis, and wrote the paper. DVB wrote the proposal, was in charge of the Phase 2 submission, and reduced the HST/STIS data. SK wrote the proposal, wrote the paper and led ground observations at the Wise Observatory. MO, WK and MH wrote the proposal and wrote the paper. SH reduced the Swift data and wrote the paper. CF, VO and SH wrote the paper.

\subsection*{Correspondence}

Correspondence should be addressed to C. Sobrino Figaredo and/or D. Chelouche.

\section*{Ethics declarations}

\subsection*{Competing interests}

The authors declare no competing interests.

\end{document}